\documentclass[11pt]{article}
\usepackage[margin=0.94in]{geometry}
\usepackage[T1]{fontenc}
\usepackage{lmodern,amsmath,amssymb,amsthm,mathtools}
\usepackage{booktabs,array,microtype,enumitem,longtable,xcolor}
\usepackage{hyperref,cleveref}
\hypersetup{colorlinks=true,linkcolor=blue!55!black,citecolor=blue!55!black,urlcolor=blue!55!black,
 pdftitle={Fifth-Power Lower Bounds for Products of Bounded-Degree Polynomials over Prime Fields},
 pdfauthor={Bin Fu and Yunhui Fu}}
\numberwithin{equation}{section}
\theoremstyle{plain}
\newtheorem{theorem}{Theorem}[section]
\newtheorem{lemma}[theorem]{Lemma}
\newtheorem{proposition}[theorem]{Proposition}
\newtheorem{corollary}[theorem]{Corollary}
\theoremstyle{definition}
\newtheorem{definition}[theorem]{Definition}
\newtheorem{example}[theorem]{Example}
\theoremstyle{remark}
\newtheorem{remark}[theorem]{Remark}
\newcommand{\Fp}{\mathbb F_p}
\newcommand{\F}{\mathbb F}
\newcommand{\Z}{\mathbb Z}
\newcommand{\E}{\mathbb E}
\newcommand{\I}{\mathbf 1}
\newcommand{\wt}{\operatorname{wt}}
\newcommand{\occ}{\operatorname{occ}}

\newcommand{\MOD}{\operatorname{MOD}}

\newcommand{\X}{\mathcal X}
\setlist[itemize]{leftmargin=*,itemsep=2pt,topsep=2pt}
\setlist[enumerate]{leftmargin=*,itemsep=2pt,topsep=2pt}
\title{\textbf{Fifth-Power Lower Bounds for Products of Bounded-Degree Polynomials over Prime Fields}\\[6pt]
}
\author{Bin Fu\thanks{University of Texas Rio Grande Valley.} \and Yunhui Fu\thanks{Southwestern University.}}
\date{}
\begin{document}
\maketitle
\begin{abstract}
Let $p$ be a fixed odd prime and $q>1$ a fixed modulus coprime to $p$ and
having an odd divisor.  We investigate exact representations of the
signed modular predicate $F_{q,n}:\{-1,1\}^n\to\{-1,1\}$ as products of
functions represented by polynomials over $\mathbb F_p$ of bounded
functional degree.  Complexity is measured by the total number of
variable occurrences in the \emph{original} monomial lists, not by the
number of factors or by circuit gates.  We write
$L_d^{(p,q)}(n)$ for the minimum such occurrence cost among exact product
representations using factors of functional degree at most $d$.
We present a fifth-power
lower-bound argument for quartic factors, giving the candidate estimate
\[
 L_4^{(p,q)}(n)=\Omega_{p,q}\!\left(\frac{n^5}{(\log(2+n))^6}\right),
\]
and a characteristic-three refinement with logarithmic denominator
$(\log(2+n))^5$.  A four-shadow counting method yields the candidate
fixed-degree extension
$L_d^{(p,q)}(n)=\Omega_{p,q,d}(n^5/(\log(2+n))^{d+2})$
for every fixed $d\ge4$.  
\end{abstract}
\section{Introduction}\label{sec:intro}
\subsection{Background: exact products of low-degree polynomials}

Polynomial methods are the main source of lower bounds for
bounded-depth circuits with modular counting gates.  Razborov and
Smolensky showed that $\mathrm{AC}^0[p]$ circuits are approximated by
low-degree polynomials over $\Fp$, and that such polynomials cannot
approximate $\MOD_q$ for $q$ coprime to $p$
\cite{Razborov1987,Smolensky1987}.  Once the bottom of the circuit may
count modulo a composite number, much less is known.  Polynomial
representations modulo composites behave very differently from those
over fields \cite{BBR1994,Green2000}, and the structure of mixed-modulus
computation has been studied through finite groups, symmetric
functions and degree reduction
\cite{BST1990,BeigelTarui1994,GrolmuszTardos2000,GrolmuszDegree2001}.
Even Williams's separation of $\mathrm{NEXP}$ from $\mathrm{ACC}^0$
\cite{Williams2014} leaves open explicit superpolynomial lower bounds
for very shallow circuits such as
$\MOD_2\circ\MOD_3\circ\MOD_2$.  Viola's survey \cite{Viola2009}
describes the closely related program of correlation bounds for
low-degree polynomials.

This paper studies a deliberately narrow model in that tradition.  The
target function must equal a \emph{product} of low-degree factors
\emph{at every point} of the cube.  Sums of products, intermediate
additions and approximation are not allowed.  The model is narrow, but
it is not artificial: a strictly layered
$\MOD_2\circ\MOD_p\circ\MOD_2[k]$ circuit is converted exactly into
such a product.  The top parity gate multiplies signs, and each middle
gate becomes one factor of degree $O(k)$ (\cref{sec:circuits};
compare~\cite[Section~16]{FuFu2026}).  Lower bounds on products
therefore imply lower bounds on the wires and weighted fan-in of these
circuits.

We measure complexity syntactically but evaluate functionally.  Over a
small field, one function on the Boolean cube has many formal
expressions, and products may cancel.  We allow all of this and charge
every variable appearance in the polynomials \emph{as supplied}.  The
measure is therefore neither the number of factors, which can be small
for trivial reasons, nor the arithmetic-circuit size studied in
functional lower bounds such as~\cite{ForbesKumarSaptharishi2016}.

\paragraph{The model.}
Throughout, $[n]=\{1,\ldots,n\}$ for $n\ge1$.
We write $\I[\mathcal E]\in\{0,1\}$ for the indicator of a statement
$\mathcal E$, $\wt(z)=\sum_j z_j$ for the Hamming weight of a bit
vector, and $\ell_n=\log(2+n)$, with natural logarithms.
Indicators are interpreted in $\mathbb F_2$ when added modulo two
and in $\Fp$ when embedded into a polynomial identity.
Fix an odd prime $p$ and a modulus $q>1$ with $\gcd(p,q)=1$.
We write $\Fp^\times=\Fp\setminus\{0\}$ for the group
of nonzero field elements.
For $x_i\in\{-1,1\}$ let $z_i=(1-x_i)/2$, so $z_i\in\{0,1\}$.
Our explicit target is the
\emph{sign-valued} predicate
\begin{equation}\label{eq:target}
 F_{q,n}(x)=(-1)^{h_{q,n}(z)},\qquad
 h_{q,n}(z)=\I\!\left[q\mid\sum_{i=1}^nz_i\right],
 \qquad F_{q,n}:\{-1,1\}^n\longrightarrow\{-1,1\}.
\end{equation}
Because $p$ is odd, a function on the sign cube has a unique
multilinear representative $\widetilde P=\sum_{A\subseteq[n]}c_Ax_A$,
where $x_A=\prod_{j\in A}x_j$ and $x_\varnothing=1$.
The \emph{functional degree} $\deg_{\rm fun}P$ is the largest $|A|$
with $c_A\ne0$ (and equals $-\infty$ for the zero function).
We seek an identity on the entire sign cube
\begin{equation}\label{eq:model}
 F_{q,n}(x)=\prod_{i=1}^{m}P_i(x),\qquad
 P_i\in\mathbb F_p[x_1,\ldots,x_n],\quad
 \deg_{\rm fun}P_i\le d.
\end{equation}
The inputs are signs, not field variables ranging over all of
$\mathbb F_p$, and the target values are embedded as the two distinct
field elements $+1$ and $-1$.  Thus $p=2$ is not part of the same
problem (\cref{sec:two}).  Every factor in \eqref{eq:model} is
necessarily nonzero on the sign cube.  This simple observation is the
main source of structure in the proof.

For the $i$th \emph{supplied} monomial list
$P_i=\sum_u c_{i,u}\prod_jx_j^{e_{i,u,j}}$ (with nonzero
coefficients), define its original occurrence cost by
$s_i=\sum_{u,j}e_{i,u,j}$. Thus $m$ is the number of factors,
$S=\sum_{i=1}^m s_i$ is their \emph{total original occurrence
cost}, and $L_d^{(p,q)}(n)$ is the minimum of $S$ over all
representations of the form \eqref{eq:model}.
Functional degree is measured after multilinear reduction,
but cost is charged \emph{before} that reduction. The formal
definitions and the support-cost comparison are given in
\cref{sec:model}. We keep $p,q,d$ fixed in every asymptotic
statement unless expressly noted. Subscripts on $\Omega$, $O$,
and $\Theta$ allow the implicit constants to depend on the
listed fixed parameters.

\subsection{Prior work and the quantitative gap}

The direct precursor is the cubic-product paper of Fu and
Fu~\cite{FuFu2026}.  It proves an exponential lower bound on the number
of factors at degree three, first over $\F_3$ and then over every prime
field $\Fp$ with $p>3$ \cite[Section~15]{FuFu2026}.  An independent-set
degree reduction \cite[Section~14]{FuFu2026} then gives, at degree four,
\begin{equation}\label{eq:old-quartic}
 L_4^{(p,q)}(n)=\Omega_{p,q}\!\left(
 \frac{n^4}{(\log(2+n))^3}\right)
\end{equation}
in the target-modulus regimes specified there.  That route discards the
quartic part of each factor at the outset and works only with the cubic
part.  Our question is whether keeping the \emph{quartic supports
inside the factors} gains a further power of $n$.  We answer yes, up to
logarithmic factors.  The new estimate is not contained in the cubic
paper and does not follow from its lifting theorem alone.

Two lines of finite-field research supply the external inputs.

\emph{Structure of polynomials with restricted range.}
Green and Tao showed that a biased polynomial of degree $d<p$ over
$\Fp$ is a function of boundedly many lower-degree polynomials
\cite{GreenTao2008}.  Refinements and applications include
Kaufman--Lovett \cite{KaufmanLovett2008} and Haramaty--Shpilka
\cite{HaramatyShpilka2010}; Bhowmick and Lovett \cite{BhowmickLovett2015}
explain why such methods behave differently when $d\ge p$.  Gowers and
Karam \cite{GowersKaram2022} restricted the variables to a subset
$S^n\subseteq\Fp^n$, and Karam \cite{Karam2026} showed that a cubic
whose image on $S^n$ misses some field element agrees on $S^n$ with a
sum of boundedly many products of affine forms.  Taking
$S=\{-1,1\}$, this says that a \emph{nonvanishing} cubic on the sign
cube is determined by a bounded number of affine observations
(\cref{thm:cubic}).  This is the only structural statement we use.
For $p\ge5$ we derive it directly from Karam's theorem in
\cref{sec:external}.  For $p=3$, where Karam's hypothesis $d<p$ fails,
we import the cubic-unit classification of
Fu--Fu~\cite[Lemma~12]{FuFu2026}.

\emph{Mixed-modulus exponential sums.}
Bourgain \cite{Bourgain2005} and Green, Roy and Straubing
\cite{GRS2005} proved that a degree-$D$ polynomial phase modulo one
integer has exponentially small correlation with the Hamming weight
modulo a coprime integer, uniformly in the coefficients (\cref{thm:corr}).
Bourgain treated an odd polynomial modulus, which already covers our
odd $p$; Green--Roy--Straubing gave the general coprime statement.  We
use this estimate to synchronize many heavy factors on two outside
assignments with different Hamming residues.  Alon--Beigel and Green
\cite{AlonBeigel2001,Green2004} give further context on how modular
predicates interact with low-degree polynomials.

Our setting differs from all of this work in three ways.  The target is
represented \emph{exactly} rather than approximated or correlated; we
count syntactic \emph{occurrences} rather than rank or circuit size;
and the quartic argument must handle \emph{many} unrelated,
nonsymmetric factors at once, each with its own exceptional set.  A
lower bound in one of the other settings does not imply ours, and
neither external input by itself gives a power of $n$ beyond
\eqref{eq:old-quartic}.

\subsection{Main results}

For general odd fields there is no identity forcing the square of a
nonvanishing factor to be one.  The first theorem therefore uses a
field-independent count of unordered matchings rather than an exchange
property special to characteristic three.
\begin{theorem}[General odd-prime-field quartic bound]\label{thm:quartic}
Fix an odd prime $p$ and an odd integer $q>1$ with $\gcd(p,q)=1$.
Assume the bounded-affine-observation theorem for nonvanishing cubics
(\cref{thm:cubic}) and the fixed-degree coprime-modulus correlation
estimate of Green--Roy--Straubing (\cref{thm:corr}). Then there are
$c_{p,q}>0$ and $n_{p,q}$ such that every representation~\eqref{eq:model}
with $d=4$ and $n\ge n_{p,q}$ has cost
\begin{equation}\label{eq:quartic-main}
 S\ge c_{p,q}\frac{n^5}{(\log(2+n))^6}.
\end{equation}
The argument does not use the quartic identity $P^2=1$.
\end{theorem}
\noindent For $p\ge5$ both assumed inputs are published theorems:
\cref{thm:cubic} follows from Karam~\cite[Corollary~1.10(iii)]{Karam2026}
and \cref{thm:corr} is \cite[Theorem~1.1]{GRS2005}.  For $p=3$ the
cubic input is \cite[Lemma~12]{FuFu2026}, from an unrefereed preprint.
\Cref{cor:even-moduli} extends every theorem below to even $q$ with an
odd prime divisor.  The status of each ingredient is collected in
\cref{sec:status}.

The strongest fixed-degree statement keeps the power five without
independent-set lifting.  The key change is to attach a four-uniform
\emph{shadow hypergraph} to each degree-$d$ factor.  A small maximal
matching in that hypergraph leaves a cubic section, so the same
calibrated obstruction applies.
\begin{theorem}[Direct bound for every fixed degree]\label{thm:direct}
Under the hypotheses of \cref{thm:quartic}, for every fixed integer
$d\ge4$ there are $c_{p,q,d}>0$ and $n_{p,q,d}$ such that
\begin{equation}\label{eq:direct}
 L_d^{(p,q)}(n)\ge c_{p,q,d}
 \frac{n^5}{(\log(2+n))^{d+2}},\qquad n\ge n_{p,q,d}.
\end{equation}
\end{theorem}
For $d=4$ this is \cref{thm:quartic}.  For comparison we also record
what the independent-set lifting of~\cite[Section~14]{FuFu2026} gives
when started from \cref{thm:quartic}.  It has a weaker polynomial
exponent for $d\ge5$, but it depends on the quartic case only, and it
shows how the two extension principles differ.
\begin{theorem}[Lifting to each fixed degree (superseded for $d\ge5$ by \cref{thm:direct})]\label{thm:all}
Under the hypotheses of \cref{thm:quartic}, for every fixed integer
$d\ge4$ there are constants $c_{p,q,d}>0$ and $n_{p,q,d}$ such that
\begin{equation}\label{eq:all}
 L_d^{(p,q)}(n)\ge c_{p,q,d}
 \frac{n^{\frac{5d}{5d-16}}}
 {(\log(2+n))^{\frac{24}{5d-16}}},\qquad n\ge n_{p,q,d}.
\end{equation}
\end{theorem}

Characteristic three has additional rigidity:
$\mathbb F_3^\times=\{\pm1\}$, so a nonvanishing polynomial
satisfies $P^2=1$ pointwise.  This forces every two disjoint quartic
supports to be repartitioned in another way, which increases the number
of matching descriptions of each union and saves one logarithm.
\begin{theorem}[Characteristic-three refinement]\label{thm:three}
If $p=3$ and $q>1$ is odd with $\gcd(3,q)=1$, the bound strengthens to
\begin{equation}\label{eq:three}
 L_4^{(3,q)}(n)=\Omega_q\left(
 \frac{n^5}{(\log(2+n))^5}\right),
\end{equation}
provided the characteristic-three cubic-unit structural theorem and
the cited correlation estimate hold as stated. Consequently, for
every fixed $d\ge4$,
\begin{equation}\label{eq:three-lift}
 L_d^{(3,q)}(n)=\Omega_{q,d}\left(
 \frac{n^{\frac{5d}{5d-16}}}
 {(\log(2+n))^{\frac{20}{5d-16}}}\right).
\end{equation}
\end{theorem}
All four theorems are new claims of this working draft and have not been
independently verified; the dependencies and remaining verification
tasks are listed in \cref{sec:status,sec:discussion}.

For the comparison table let $\ell=\ell_n=\log(2+n)$.
\begin{table}[ht]
\centering\small
\caption{Occurrence lower bounds for fixed $p,q$ in the regime of the
cited theorems.  The rows marked ``new'' are unverified research-draft
claims.}
\label{tab:intro-bounds}
\begin{tabular}{@{}lll@{}}\toprule
Method / status & Degree & Occurrence lower bound \\\midrule
Fu--Fu cubic plus lifting~\cite{FuFu2026} & $4$ & $\Omega(n^4/\ell^3)$\\
Fu--Fu cubic plus lifting~\cite{FuFu2026} & fixed $d\ge4$ & $\Omega(n^{d/(d-3)}/\ell^{3/(d-3)})$\\
Quartic matching (new, \cref{thm:quartic}) & $4$, odd $p$ & $\Omega(n^5/\ell^6)$\\
Matching exchange (new, \cref{thm:three}) & $4$, $p=3$ & $\Omega(n^5/\ell^5)$\\
Four-shadow cover (new, \cref{thm:direct}) & fixed $d\ge4$ & $\Omega(n^5/\ell^{d+2})$\\
\bottomrule\end{tabular}
\par\smallskip
\footnotesize $\ell=\log(2+n)$.  Constants may depend on the fixed parameters.
\end{table}

\paragraph{Circuit consequences.}
Combined with the exact encoding of \cref{sec:circuits}, the
characteristic-three bounds give, for simple strictly layered
$\MOD_2\circ\MOD_3\circ\MOD_2[2]$ circuits computing $F_{q,n}$,
wire and gate lower bounds of order $n^{5/2}/\ell^{5/2}$ and
$n^{5/3}/\ell^{5/3}$.  The cubic-only bounds are $n^2/\ell^{3/2}$ and
$n^{4/3}/\ell$.  The encoding is an exact identity; the numerical
improvement is conditional on the new fifth-power theorems
(\cref{thm:circuit-fifth,thm:circuit-direct}).

\subsection{Overview of the proof}

The difficulty is that a representation may use \emph{many} unrelated,
nonsymmetric quartic factors.  Fix parameters
\[
 r=\lceil\ln n\rceil,\qquad k=\Theta_{p,q}(r),\qquad
 t=\Theta_{p,q}(n/k^3),
\]
and call a factor \emph{heavy} if $s_i\ge S/t$ and \emph{light}
otherwise; there are at most $t$ heavy factors.  The proof has four
steps.

\begin{enumerate}
\item \emph{Cancelling the heavy factors} (\cref{sec:calibration}).
On a retained $k$-set $K$, the section of a quartic factor is fixed by
its $O(k^3)$ retained coefficients of degree at most three, which are
polynomials of degree at most four in the outside variables; the
degree-four coefficients are constants.  With at most $t\asymp n/k^3$
heavy factors there are $O(n)$ such observations in total, a small
enough linear budget that the correlation estimate yields \emph{one}
fiber of the joint coefficient map containing outside assignments $y_0,y_s$
of two prescribed Hamming residues.  All heavy factors take the same
values at $y_0$ and $y_s$, so they cancel from the quotient of the two
product identities.
\item \emph{Reducing light factors to bounded observations}
(\cref{sec:cluster,sec:parity}).
Suppose no light factor has $r$ pairwise disjoint quartic supports
inside $K$.  Then each light factor has a vertex cover of size $<4r$.
Once the cover is fixed, both sections are nonvanishing cubics, hence
lookups of $O(1)$ affine forms by \cref{thm:cubic}.  Projecting
$\Fp^\times$ to its $2$-primary quotient and applying Lucas's theorem
and Vandermonde's identity \cite{Lucas1878,Fine1947} turn the product of
ratios into an $\F_2$-sum of $n^{O(1)}$ \emph{selector--affine-observed}
terms, each involving at most a field-dependent number of factors.
\item \emph{The parity contradiction} (\cref{sec:targetparity,sec:forcing}).
One random partition of $K$ into $p$-tuples makes every such term
independent of some identified variable, so the full-parity coefficient
of the sum vanishes.  The two calibrated target values, however, have
full-parity coefficient one on the $k/p=2^a$ identified variables.
Hence \emph{every} retained $k$-set contains an $r$-matching of quartic
supports of a single light factor.
\item \emph{Counting} (\cref{sec:count}).
Double counting shows that the number of such matching unions is at
least $\binom n{4r}/\binom k{4r}\ge((n-4r)/k)^{4r}$.  On the other
hand each union is charged to an \emph{unordered} set of $r$ supports
of one light factor, so the number of unions is at most
$\sum_{i}\binom{s_i}{r}\le(e/r)^r S^r/t^{r-1}$.
\end{enumerate}
Taking $r$th roots in the last step gives
\[
 S\;\gtrsim\;
 \underbrace{r}_{\text{unordered}}\cdot
 \underbrace{\frac{n}{r^3}}_{t}\cdot
 \underbrace{\left(\frac nr\right)^4}_{(n/k)^4}
 \;=\;\frac{n^5}{r^6}.
\]
Thus the fifth power comes from the product of the heavy-factor budget
$t\asymp n/\log^3n$ with the incidence factor $(n/k)^4$.  The
logarithmic loss comes from $k\asymp\log n$ and from the $k^3$
observations per heavy factor.  Over $\F_3$, the exchange lemma gives
each union at least $r!$ matching descriptions, which saves one more
factor $r$.  For degree $d$, replacing quartic supports by four-element
subsets of supports (the \emph{four-shadow}) keeps the cubic reduction
in step~2, while the heavy budget becomes $t\asymp n/k^{d-1}$.
\Cref{sec:method} lists the parameters in the order in which they are
chosen.

\subsection{What is new, and organization}

Relative to~\cite{FuFu2026}, the new ingredients are:
(i) the joint calibration of all heavy factors through \emph{one} fiber
of their coefficient map (\cref{prop:calibration});
(ii) a \emph{selector-aware} version of the random $p$-tuple clustering
of~\cite[Section~15]{FuFu2026}, which works simultaneously for
polynomially many terms with different short exceptional sets
(\cref{lem:cluster});
(iii) the application of the Lucas--Vandermonde parity expansion to
\emph{ratios} of sections at two outside assignments
(\cref{lem:ratio-selector,lem:term-count});
(iv) the unordered matching-incidence count (\cref{lem:incidence,lem:moment})
and, over $\F_3$, the exchange and factorial-multiplicity lemmas
(\cref{lem:exchange,lem:factorial}); and
(v) the four-shadow cover that keeps the exponent five at every fixed
degree (\cref{sec:direct}).

\Cref{sec:model,sec:method} define the model and fix the parameters;
\cref{sec:external} states the two imported inputs and derives the
$p\ge5$ cubic input from Karam's theorem;
\cref{sec:calibration,sec:cluster,sec:parity,sec:targetparity}
develop the tools; and \cref{sec:forcing,sec:count} prove
\cref{thm:quartic}.  \Cref{sec:lifting,sec:direct,sec:three} treat
lifting, the direct fixed-degree bound and characteristic three;
\cref{sec:two} explains why $p=2$ needs a different model; and
\cref{sec:circuits} gives the circuit consequences.
\Cref{sec:status,sec:discussion} record the status of every claim and
the checks that remain.  A different model, bounded affine-lookup
products, is the subject of separate work in preparation; nothing here
depends on it.
\section{Definitions and syntactic occurrence cost}\label{sec:model}
\begin{definition}[Canonical functional degree]\label{def:fun-degree}
For odd $p$, evaluation on $\X_n=\{-1,1\}^n$ identifies
$\Fp[x_1,\ldots,x_n]/(x_1^2-1,\ldots,x_n^2-1)$
with the space of $\Fp$-valued functions on $\X_n$. Every function
has a unique multilinear representative
\[
 \widetilde P(x)=\sum_{A\subseteq[n]}c_A x_A,
 \qquad x_A=\prod_{j\in A}x_j.
\]
Its degree is the \emph{functional degree} of $P$, written
$\deg_{\rm fun}(P)$. All degree assertions on the sign cube refer to this
canonical representative. On the Boolean bit cube $\{0,1\}^N$ we
use the analogous unique multilinear representative modulo
$z_j^2-z_j$ and the same term \emph{functional degree}.
For odd $p$, the substitution $x_j=1-2z_j$ preserves functional
degree in both directions.
\end{definition}
\begin{definition}[Original occurrence cost]\label{def:cost}
Suppose a factor is supplied as a monomial list
$P_i=\sum_{u}c_u\prod_jx_j^{e_{u,j}}$. Its cost is
$s_i=\sum_{u,j}e_{u,j}$, counting each original variable appearance,
and $S=\sum_i s_i$. Identically zero terms may be removed.
The minimum cost of any exact representation~\eqref{eq:model} is
$L_d^{(p,q)}(n)$, with value $+\infty$ if no representation exists.
The empty product has cost zero and equals $1$.
For a specific supplied polynomial expression $Q$, we also write
$\occ(Q)$ for its original monomial-list occurrence cost.
All occurrences are counted with multiplicity in the original
list; the cost $S$ does not include a separate charge for gates,
coefficients, or factors.
\end{definition}
Replacing a monomial by its multilinear representative cannot increase
occurrence cost. Collecting identical monomials can only decrease it;
therefore any bound for canonical support counts is charged against
the originally supplied cost. Because the target is nowhere zero,
all factors are nonzero on the sign cube. Constant nonzero factors
can be absorbed into one nonconstant factor at no additional cost,
so we assume every remaining factor has $s_i\ge1$ and hence
\begin{equation}\label{eq:mS}
 m\le S.
\end{equation}
\paragraph{Variable restrictions and sign/bit conventions.}
For a retained coordinate set $K\subseteq[n]$, $x_K$ denotes the
coordinates $(x_j)_{j\in K}$ in their natural order, while
$y=(x_j)_{j\notin K}\in\{-1,1\}^{n-|K|}$ denotes the outside sign vector.
We always convert signs to bits componentwise:
$z_K=(1-x_K)/2$, $z^{\rm out}(y)=(1-y)/2$ and
$y(z)=1-2z$. For outside signs, define
$\wt_-(y):=\wt(z^{\rm out}(y))$, the number of negative
coordinates. Consequently,
$h_{q,n}(z_K,z^{\rm out}(y))
 =\I[q\mid\wt(z_K)+\wt_-(y)]$.
This identity fixes the types of all arguments in subsequent
restricted target evaluations.

For a quartic factor let
\begin{equation}\label{eq:hypergraph}
 H_i=\{A\in\tbinom{[n]}4:c_{i,A}\ne0\},\qquad h_i=|H_i|.
\end{equation}
The four-element sets in $H_i$ are called \emph{quartic supports}.
They form a four-uniform hypergraph. For $K\subseteq[n]$,
its induced quartic-support hypergraph is
$H_i[K]:=\{A\in H_i:A\subseteq K\}$.
Each support costs at least four original occurrences, so $h_i\le s_i$.

\begin{example}[Functional reduction does not increase our charge]
Over an odd prime field, the originally written monomial
$x_1^3x_2^2$ has five variable occurrences but agrees on the sign
cube with $x_1$, which has one occurrence.  We charge the original
cost five if the former expression is supplied; for a lower bound,
we may replace it by its canonical representative at cost one.
Likewise, polynomial factors may cancel monomials upon multiplication,
but their \emph{individual} original occurrences remain chargeable.
This is why we first normalize each factor without ever increasing
$S$ and then count canonical supports.
\end{example}

\paragraph{Notation discipline.}
Throughout the algebraic proof, $p$ is the coefficient-field
characteristic, $q$ is the target modulus, $n$ is the number of input
variables, and $d$ is the fixed functional-degree bound. For a product,
$m$ counts factors and $S$ counts their original occurrences. For a
quartic factor, $H_i$ is its four-uniform support hypergraph and $h_i$
is its number of edges; neither notation denotes the target indicator
$h_{q,n}$. New auxiliary budgets are introduced at their point of use.
The outer choice of all budgets precedes the choice of the retained
set, and the outside calibration assignments precede any clustering
partition. In the later circuit section we use $G(C)$ for gates rather
than recycling the occurrence-cost symbol $S$.

\paragraph{Convention on logarithms.}
As stated in the introduction, all logarithms in exponents of the form
$e^{(\cdot)}$ and in the budget
inequalities are natural. The parameter $r=\lceil\ln n\rceil$ then
satisfies $r\ge\ln n$, which is what the estimates
$t^{1/r}\le e$ for $t\le n$ and $\ln(m+\Delta)\le6r$ for $m<n^5$ use.
Replacing $\ln$ by $\log_2$ only changes constants.

\section{Summary of the method}\label{sec:method}
The numerical improvement comes from a fixed hierarchy of parameters.
Let $r$ denote the number of pairwise disjoint quartic supports sought
in one factor, $k$ the size of a retained coordinate set, and $t$
the upper bound on the number of heavy factors. Their planned sizes are
\begin{equation}\label{eq:hierarchy}
 r\asymp\ln n,\qquad k\asymp_{p,q}\ln n,\qquad
 t\asymp_{p,q}\frac{n}{k^3}.
\end{equation}
The letters denote
\emph{different} resources: $r$ grows with the logarithm of the input
length, $k$ is a larger constant multiple of that logarithm, and $t$
is almost linear in $n$.  Their order of selection matters and is as
follows.  First the field $\Fp$ and the modulus $q$ are fixed; then the
constants $R_p$ of \cref{thm:cubic}, $\Delta=2^{v_2(p-1)-1}$, the
correlation exponent $\eta_4=\eta(p,q,4)$ of \cref{thm:corr}, and the
selector observation budget $K_0=2R_p\Delta$, all independent of $n$.
Next the clustering lemma fixes $r$ and $k=\Theta_{p,q}(\log n)$ with
$k/p$ a power of two, and only then is the heavy-factor threshold
$t=\Theta_{p,q}(n/(k+1)^3)$ chosen.  For each individual $k$-set $K$
one joint coefficient map $G_K$ calibrates all heavy factors, so the
outside assignments $y_0,y_s$ may depend on $K$.  The clustering
partition is chosen last, after $y_0,y_s$, and must work simultaneously
for every selector term of every light factor; the incidence count
applies because the final statement quantifies over every $k$-set.
\begin{enumerate}
\item \textbf{Heavy-factor calibration.} With threshold $s_i\ge S/t$,
there are at most $t$ heavy factors. Each quartic restriction to $k$
variables is determined by at most $O(k^3)$ polynomial coefficient
observations of the outside variables. A mixed-modulus estimate
produces two outside assignments of different Hamming residues that
agree on every observation of every heavy factor.
\item \textbf{Vertex covers for light factors.} If a light factor has
no matching of $r$ disjoint quartic supports within a retained
$k$-set, a maximal matching gives a hitting set of size less than
$4r$. Fixing this set leaves a nonvanishing cubic section.
\item \textbf{Cubics become bounded affine observations.} Fu--Fu's
cubic theorem bounds the number of affine observations for each
section by a field-dependent constant, denoted $R_p$ in \cref{thm:cubic},
even though the affine forms may involve
all remaining variables.
\item \textbf{Multiplication becomes parity.} The cyclic group
$\Fp^\times$ is projected to its $2$-primary quotient. Lucas's
binary digit test and Vandermonde's identity express the difference
of two target indicators as a parity sum of bounded products of
selector--affine-observed functions.
\item \textbf{Simultaneous $p$-tuple clustering.} A single partition
of the $k$ retained variables into $p$-tuples makes every selector
term omit at least one new Boolean variable. The target's full
parity coefficient on a power-of-two number of new variables is
nonzero, yielding a contradiction. Thus each retained $k$-set
contains an $r$-matching belonging to one light factor.
\item \textbf{Incidence and lifting.} Counting matching unions against
all $k$-sets, and using $\sum_{\rm light}s_i^r\le S^r/t^{r-1}$,
gives $S=\Omega(rt(n/k)^4)=\Omega(n^5/(\log n)^6)$, the factor $r$ coming from counting unordered matchings.
The four-shadow cover of \cref{sec:direct} extends the result to every
fixed degree with the same power of $n$; Fu--Fu's independent-set
degree reduction~\cite[Section~14]{FuFu2026} gives a weaker extension.
\item \textbf{Application to modular circuits.} The $j$th middle $\MOD_3$ gate in a layered circuit, receiving
$t_j$ bottom parity outputs of fan-in at most $k$
becomes the signed polynomial $1+H^2$ of degree at most $2k$ and
occurrence cost at most $2k(t_j+1)^2$. Multiplying at the top parity
gate gives a product representation with controlled cost. The
conversion is exact; the quantitative fifth-power improvement is
conditional on the new quartic estimate.
\end{enumerate}
The proof for $p=3$ has one additional combinatorial ingredient:
$P_i^2=1$ forces $(r!)^2$ ordered matching descriptions per union,
contributing $r^2$ after taking $r$th roots. No such assertion is
used in the general-$p$ theorem.

\paragraph{Proof readability convention.}
Throughout the remainder of the paper, each proof includes the
intermediate combinatorial, algebraic, or parameter-counting step that
is most easily lost in a compressed derivation.  The added details
explain the arguments already stated; they do not independently
validate the imported cubic and correlation theorems, or turn the
candidate fifth-power bounds into refereed results.

\section{External structural and analytic inputs}\label{sec:external}
There are exactly two non-elementary inputs in the proposed proof.
Both are stated in the form needed below, so that the dependence on
published work and on the Fu--Fu preprint can be audited independently.

The first imported result is a \emph{structural} statement rather than a
lower bound.  It says that a cubic polynomial avoiding zero on the sign
cube cannot depend on arbitrarily many independent affine directions.
This is precisely what will remain of a higher-degree factor after a
short vertex cover is fixed.

\begin{theorem}[Bounded observations for nonvanishing cubics]\label{thm:cubic}
For each fixed odd prime $p$ there is an integer $R_p\ge1$ such that,
for every integer $N\ge1$ and every polynomial $U\in\Fp[x_1,\ldots,x_N]$
with functional degree at most three satisfying
$U(x)\ne0$ on $\{-1,1\}^N$, there exist affine forms
$A_1,\ldots,A_{R_p}$ over $\Fp$ and a lookup map
$H:\Fp^{R_p}\to\Fp$ with
\begin{equation}\label{eq:bounded-cubic}
 U(x)=H(A_1(x),\ldots,A_{R_p}(x))
 \qquad(x\in\{-1,1\}^N).
\end{equation}
The constant $R_p$ depends only on the field, not on the number of
variables or the syntactic cost of $U$.
\end{theorem}
\noindent\emph{Provenance.} For $p=3$ this is the cubic-unit
classification of Fu--Fu~\cite[Lemma~12]{FuFu2026}, an \emph{unrefereed}
preprint; we import it without reproof.  For $p>3$ the statement is
Fu--Fu~\cite[Section~15.2, Lemma~36]{FuFu2026}, and it follows in a few lines from a
\emph{published} theorem of Karam.  Because this derivation is the only
place where the hypothesis $3<p$ enters, we give it in full.

\begin{proof}[Derivation of \cref{thm:cubic} for $p>3$ from Karam's theorem]
Karam~\cite[Corollary~1.10(iii)]{Karam2026} states the following.  Let $p$
be a prime, $d=3<p$, and $S\subseteq\Fp$ nonempty.  There is a constant
$C=C(p,3)$ such that for every $N$ and every polynomial
$P:\Fp^N\to\Fp$ of degree at most three with $P(S^N)\ne\Fp$ one has
$\operatorname{rk}_{1,S}(P)\le C$.  By definition, this means that there is a
polynomial $P_0$ of degree at most three with $P_0(S^N)=\{0\}$ such that
$P-P_0$ is a sum of at most $C$ polynomials, each of degree at most three
and each a \emph{product of polynomials of degree at most one}.

Take $S=\{-1,1\}$, which is nonempty since $p$ is odd, and let $P$ be the
multilinear representative of $U$; it has degree at most three by
assumption.  Since $U$ never vanishes on $\{-1,1\}^N$, we have
$P(S^N)\subseteq\Fp^\times\ne\Fp$, so Karam's theorem applies.  On
$S^N$ we have $P_0=0$, hence
\[
 U(x)=\sum_{j=1}^{C}\prod_{l=1}^{3}L_{jl}(x)\qquad(x\in\{-1,1\}^N),
\]
where each $L_{jl}$ is an affine form.  Indeed a summand of degree at
most three that is a product of polynomials of degree at most one has at
most three nonconstant factors, because degrees add in the integral domain
$\Fp[x]$; constant factors are absorbed into one affine factor, and the
product is padded with the constant $1$.  List the $3C$ forms $L_{jl}$ as
$A_1,\ldots,A_{R_p}$ with $R_p:=3C$, and let
$H(a)=\sum_{j}\prod_{l}a_{jl}$.  Then $U=H(A_1,\ldots,A_{R_p})$ on the sign
cube.  The forms may involve all coordinates; only their number is
bounded, so this is not a junta statement.  For $p=3$ the hypothesis
$d<p$ of Karam's theorem fails, which is why $p=3$ is imported from
Fu--Fu's separate argument.
\end{proof}

The second input is analytic and serves a different purpose.
Even after imposing many low-degree coefficient observations, the outside
Hamming weight cannot become concentrated in only one residue class,
provided the observation budget is below a fixed fraction of the
number of outside variables.  This is the mechanism for cancelling
heavy factors.

\begin{theorem}[Fixed-degree mixed-modulus decay]\label{thm:corr}
Let $p\ge3$ be an odd prime, $q>1$ an integer with
$\gcd(p,q)=1$, and $D_{\mathrm{poly}}\ge1$ an integer. There exist $\eta=\eta(p,q,D_{\mathrm{poly}})>0$ and
$N_0=N_0(p,q,D_{\mathrm{poly}})\ge1$ such that,
for every $N\ge N_0$, every polynomial
$Q:\{0,1\}^N\to\Fp$ of functional degree at most $D_{\mathrm{poly}}$,
every nonzero $b\in\Z/q\Z$, and
$\omega_p=\exp(2\pi i/p)$, $\zeta_q=\exp(2\pi i/q)$,
where $\omega_p^a$ for $a\in\Fp$ uses any integer lift of $a$,
\begin{equation}\label{eq:corr}
 \left|\E_{z\in\{0,1\}^N}
 \omega_p^{Q(z)}\zeta_q^{b\sum_i z_i}\right|
 \le\exp(-\eta N).
\end{equation}
The bound is uniform in the coefficients and supports of $Q$.
\end{theorem}
\noindent\emph{Provenance.}  This is a \emph{published} theorem.
Green, Roy and Straubing~\cite[Theorem~1.1]{GRS2005} (Th\'eor\`eme~0.1
in the French abridged version) study the sums
$S=2^{-N}\sum_{x\in\{0,1\}^N}e_m(a(x_1+\cdots+x_N))\,e_{q'}(P(x))$, where
$m,q'$ are relatively prime, $1\le a<m$, and $P$ is a polynomial of degree
at most $d$ with coefficients in $\Z_{q'}$.  They prove that there is
$\mu_d=\mu_d(m,q')\in(0,1)$, depending only on $m$, $q'$ and $d$, with
$|S|<\mu_d^{\,N}$ for every $N>0$.  Our \cref{thm:corr} is the special
case $q'=p$ (a prime), $m=q$, $a=b\in\{1,\ldots,q-1\}$, and
$P=Q$ read through integer lifts of its coefficients; it holds with
$\eta=-\ln\mu_d$ and $N_0=1$.  The bound was first stated by
Bourgain~\cite{Bourgain2005}, whose argument covers an odd polynomial
modulus; since our polynomial modulus $p$ is odd, Bourgain's case
already suffices, and Green--Roy--Straubing give a proof for every
coprime pair.  Two points matter for later use.  First,
$\mu_d$ does not depend on the coefficients of $Q$, so the bound is uniform
over all polynomials of degree at most $D_{\mathrm{poly}}$, in particular over
all $\Fp$-linear combinations $\sum_j\lambda_jG_j$ appearing in
\cref{lem:fiber}.  Second, the zero polynomial is covered, since the sum is
then $((1+\zeta_q^{b})/2)^N$ of modulus $|\cos(\pi b/q)|^N<1$ for
$b\not\equiv0\pmod q$.  The bound depends on the polynomial degree
$D_{\mathrm{poly}}$ through $\mu_d$, on the two moduli, and on nothing
else.
Sections~\ref{sec:calibration}--\ref{sec:count} use $D_{\mathrm{poly}}=4$; \cref{sec:direct}
uses $D_{\mathrm{poly}}=d$.
It applies to any linear combination of a collection of polynomial
observations, provided each has degree at most $D_{\mathrm{poly}}$. Replacing
$x_i\in\{\pm1\}$ by $z_i=(1-x_i)/2$ preserves that degree
for odd $p$.

\paragraph{Why these hypotheses are logically separate.}
The cubic theorem is applied only \emph{after} a matching cover has
reduced each section to degree three; it says nothing on its own about
quartic supports.  The correlation theorem is applied only to the
coefficient functions of the \emph{heavy} factors, and those functions
have degree at most the original fixed degree.  Neither theorem
requires a relation between the affine forms used for different
light factors, because the simultaneous clustering is proved here.

\begin{remark}[Precise dependency status]
The correlation theorem is a published external result
(\cite{GRS2005}).  The cubic structure assertion for $p>3$ is derived
above from Karam's published theorem.  Only the characteristic-three
input, \cite[Lemma~12]{FuFu2026}, rests on an unrefereed preprint.
Consequently the new arguments of this paper depend on published inputs
alone when $p\ge5$, and on one unrefereed lemma when $p=3$.
We use these results as hypotheses, not as newly reproved claims.
\end{remark}

\section{Calibrating quartic factors on different residues}\label{sec:calibration}
In this and the next three quartic sections, write
$\eta_4:=\eta(p,q,4)$ and $N_{0,4}:=N_0(p,q,4)$ for the
positive constants from \cref{thm:corr}, with polynomial degree
parameter $D_{\mathrm{poly}}=4$. The observation count
$D_{\mathrm{obs}}$ below is independent of that degree parameter.
Fix a retained set $K\subseteq[n]$ of size $k$, write
$y\in\{-1,1\}^{n-k}$ for the outside signs, and put
$z=z^{\rm out}(y)=(1-y)/2\in\{0,1\}^{n-k}$.
All weights of $y$ below mean $\wt_-(y)=\wt(z)$. The key point is that a heavy
factor can be recorded by its low-order retained coefficients, rather
than by its exponentially many values on the retained cube.

The heavy-factor argument does not need to remember all
$2^k$ values of a retained section.  Its multilinear coefficients
are enough, and the top retained degree-four coefficients do not depend
on the outside variables at all.  The following lemma isolates the
resulting $O(k^3)$ information budget.

\begin{lemma}[Coefficient section observations]\label{lem:coef}
For a family of $t_0$ quartic factors and a fixed retained set $K$
of size $k$, there is a polynomial observation map
$G:\{0,1\}^{n-k}\to\Fp^{D_{\mathrm{obs}}}$ with
\begin{equation}\label{eq:Bk}
 D_{\mathrm{obs}}\le t_0B(k),\qquad B(k):=\sum_{a=0}^3\binom{k}{a}
 \le(k+1)^3,
\end{equation}
such that every coordinate of $G$ has degree at most four and
\begin{equation}\label{eq:coefs-sync}
 G(z)=G(z')\implies
 P_i(x_K,y(z))=P_i(x_K,y(z'))
 \quad\text{for all }i\text{ in the family, }x_K\in\{-1,1\}^K.
\end{equation}
\end{lemma}
\begin{proof}
Multilinearize $P_i$ and group its monomials by the part of their
supports lying in $K$:
\[
 P_i(x_K,y)=\sum_{\substack{A\subseteq K\\|A|\le4}}
                  c_{i,A}(y)x_A.
\]
The coefficient $c_{i,A}$ has degree at most $4-|A|$ in $y$.
For $|A|=4$ it is a constant, so that coefficient is independent of
the outside assignment. List all the functions $c_{i,A}$ for
$|A|\le3$ across all selected factors, padding by zero if desired.
Their number is at most $t_0B(k)$, and their degrees are at most
four. Equality of this list at two outside assignments implies
identical retained sections for every selected factor. Finally,
$B(k)\le(k+1)^3$ holds for every $k\ge1$: for $k\ge3$ compare
$1+k+\binom k2+\binom k3$ with $1+3k+3k^2+k^3$;
for $k=1,2$ it is immediate.

\par\smallskip\noindent\emph{Coefficient bookkeeping in explicit form.}
If $P_i(x)=\sum_{T\subseteq[n]} a_{i,T}x_T$ is its canonical
representative, the coefficient used above is
\[
 c_{i,A}(y)=\sum_{\substack{T\subseteq[n]\\T\cap K=A}}
                  a_{i,T}y_{T\setminus K}.
\]
Indeed, each canonical monomial has a unique intersection with $K$,
so no term is omitted or counted in two different retained coefficients.
If $|A|=4$, the degree-four assumption forces $T=A$, and therefore
$c_{i,A}=a_{i,A}$ is independent of $y$.  This explicit formula also
shows that substituting $y=1-2z$ gives the same upper bound on the
functional degree of each observed function on the bit cube.

\end{proof}

The coefficient map just constructed may be highly
nonuniform and its fibers may have very different sizes.  We use a
largest fiber so that its density has a simple universal lower bound.
Character orthogonality then translates the mixed-modulus correlation
estimate into the simultaneous presence of every target residue.

\begin{lemma}[One fiber meeting all target residues]\label{lem:fiber}
Suppose $G:\{0,1\}^N\to\Fp^{D_{\mathrm{obs}}}$ has coordinate degrees at most
four and $N\ge N_{0,4}$. If
\begin{equation}\label{eq:fiber-budget}
 D_{\mathrm{obs}}\log p+\log(q-1)<\eta_4 N,
\end{equation}
then some fiber of $G$ meets every residue class of $\sum_i z_i$
modulo $q$.
\end{lemma}
\begin{proof}
A largest fiber $Y=G^{-1}(a)$ has density
$\delta\ge p^{-D_{\mathrm{obs}}}$. Additive-character orthogonality gives
\[
 \I[G(z)=a]=p^{-D_{\mathrm{obs}}}\sum_{\lambda\in\Fp^{D_{\mathrm{obs}}}}
 \omega_p^{\sum_j\lambda_j(G_j(z)-a_j)}.
\]
For each $b\in\{1,\ldots,q-1\}$, apply
\cref{thm:corr} to the polynomial
$Q_\lambda(z)=\sum_j\lambda_jG_j(z)$. The triangle inequality
gives
\begin{equation}\label{eq:fibercorr}
 \bigl|\E\I[z\in Y]\zeta_q^{b\wt(z)}\bigr|
 \le e^{-\eta_4 N}.
\end{equation}
Fourier inversion on the cyclic group $\Z/q\Z$ yields, for each
residue $s$,
\begin{align*}
 \Pr[z\in Y,\wt(z)\equiv s\!\!\!\pmod q]
 &=\frac1q\sum_{b=0}^{q-1}\zeta_q^{-bs}
    \E[\I[z\in Y]\zeta_q^{b\wt(z)}]\\
 &\ge \frac{p^{-D_{\mathrm{obs}}}-(q-1)e^{-\eta_4 N}}q>0.
\end{align*}
The strict positivity follows from~\eqref{eq:fiber-budget}.
The same one fiber therefore supplies all residues.

\par\smallskip\noindent\emph{The cancellation in the character average.}
The character expansion has exactly $p^{D_{\mathrm{obs}}}$ summands,
each with prefactor $p^{-D_{\mathrm{obs}}}$.  For every fixed nonzero
$b\pmod q$, the polynomial in the $\lambda$th summand has degree at
most four, including when it is constant.  Consequently the bound
$e^{-\eta_4N}$ remains valid after averaging over all $\lambda$;
there is no additional factor $p^{D_{\mathrm{obs}}}$ on the
right-hand side of~\eqref{eq:fibercorr}.  In Fourier inversion,
the $b=0$ summand is exactly $\delta$, while the sum of the
absolute values of the other $q-1$ summands is at most
$(q-1)e^{-\eta_4N}$.  The strict inequality in
\eqref{eq:fiber-budget} is precisely what keeps this main term
larger than the total error, simultaneously for every residue $s$.

\end{proof}

We now apply the two preceding lemmas to all heavy
factors at once.  Importantly, the same pair of outside assignments
must work for every heavy factor; choosing separate pairs would not
allow their cancellation in the product identity.

\begin{proposition}[Simultaneous heavy-factor calibration]\label{prop:calibration}
Suppose at most $t$ quartic factors are designated heavy and
$k\le n/2$. If
\begin{equation}\label{eq:heavy-budget}
 t(k+1)^3\log p+\log(q-1)<\eta_4(n-k),
 \qquad n-k\ge N_{0,4},
\end{equation}
then for every $K\in\binom{[n]}k$ there exist outside assignments
$y_0$ and $y_s$ with $\wt_-(y_0)\equiv0$ and $\wt_-(y_s)\equiv s$
modulo $q$, respectively, for any prescribed $s\in\Z/q\Z$,
such that every heavy factor has identical retained sections at
$y_0$ and $y_s$.
\end{proposition}
\begin{proof}
Fix the retained coordinate set $K$ and let $t_0\le t$ be the
actual number of heavy factors.  By \cref{lem:coef}, collecting
all nonconstant retained-section coefficients of all these
factors produces a joint map
\[
 G_K:\{0,1\}^{n-k}\longrightarrow\mathbb F_p^{D_{\mathrm{obs}}},
 \qquad D_{\mathrm{obs}}\le t_0B(k)\le t(k+1)^3.
\]
Its coordinate degrees are at most four.  The numerical
hypothesis \eqref{eq:heavy-budget} is therefore stronger than
the fiber condition \eqref{eq:fiber-budget} with $N=n-k$.
Apply \cref{lem:fiber} to this joint map.  One of its fibers
meets \emph{every} outside Hamming-weight residue, so it contains
an outside sign assignment $y_0$ with $\wt_-(y_0)\equiv0$
and another $y_s$ with $\wt_-(y_s)\equiv s\pmod q$.  Both have the same coefficient vector
$G_K$.  Equality of coefficient vectors implies equality of
retained polynomial sections by \cref{eq:coefs-sync}; hence the
same pair $(y_0,y_s)$ simultaneously calibrates every heavy
factor, as claimed.  The pair is allowed to depend on $K$,
which is consistent with the later incidence argument.

\par\smallskip\noindent\emph{Why one fiber is essential.}
Let $z^{(0)},z^{(s)}$ be the two bit vectors chosen from the same
fiber, and set $y_0=1-2z^{(0)}$, $y_s=1-2z^{(s)}$.
The map $z\mapsto y=1-2z$ is a bijection between the two cubes,
so it preserves the distinction between the prescribed residue
conditions.  Because $G_K$ concatenates observations from \emph{all}
heavy factors, its equality at $z^{(0)}$ and $z^{(s)}$ implies every
coefficient equality $c_{i,A}(y_0)=c_{i,A}(y_s)$ for every heavy $i$.
The degree-four coefficients are already constant, hence the two
canonical retained polynomials are identical, not merely equal at
one retained input.  In particular, the cancellation later holds
pointwise for every $x_K$.

\end{proof}

\section{Selector-aware clustering over an odd prime field}\label{sec:cluster}
Selectors record short exceptional sets on which the cubic
classification is not available until coordinates are fixed.
We state the clustering lemma in a form that will handle bounded
products of many different cubic observations.

\begin{definition}[Selector--affine-observed term]\label{def:term}
Fix an integer $K_0\ge1$ and an exceptional coordinate set
$B\subseteq[k]$. A selector--affine-observed Boolean term is a map
$T:\{0,1\}^k\to\F_2$ of the form
\begin{equation}\label{eq:term}
 T(z)=\I[z_B=e]\cdot
 H(A_1(z_{[k]\setminus B}),\ldots,
   A_{K_0}(z_{[k]\setminus B})),
\end{equation}
where $e\in\{0,1\}^B$, the $A_j$ are affine functions over
$\Fp$ of the bit coordinates embedded in $\Fp$,
and $H:\Fp^{K_0}\to\F_2$ is arbitrary. Addition and
multiplication of the outputs take place over $\F_2$.
\end{definition}

A single bounded-observation term can be made
independent of one variable by grouping coordinates with equal
coefficient vectors.  We need one partition working for a whole
polynomially large family, even when each term has a different short
exceptional set.  The next lemma makes the common partition possible.

\begin{lemma}[Simultaneous selector-aware $p$-tuple clustering]
\label{lem:cluster}
Fix an odd prime $p$, a positive integer $K_0$, and fixed constants
$a_0,b_0>0$. There is $C=C(p,K_0,a_0,b_0)$ such that the following
holds for all sufficiently large $n$. Set
$r=\lceil\log n\rceil$. There is an integer $k$ satisfying
\begin{equation}\label{eq:cluster-size}
 Cr\le k<2Cr,
\end{equation}
with $k/p$ a power of two, such that for any family of
$J\le\exp(a_0r)$ selector--affine-observed terms on $k$ bits,
each using at most $K_0$ affine observations and an exceptional
set of size at most $b_0r$, there is a partition of the $k$ bits
into $p$-tuples with this property: after identifying all the bits
in each tuple, every term is independent of at least one of the
$M=k/p$ new bits.
\end{lemma}
\begin{proof}
Choose an integer $A$ with $2^A\ge p^{K_0}$ and define
$L=p2^A$ and $Q=L!$. The number of possible coefficient vectors
for the $K_0$ affine observations at a given input coordinate is at
most $p^{K_0}\le L/p$. Choose a constant $H_0$ so large that
\begin{equation}\label{eq:H0}
 H_0>b_0+Q(a_0+2).
\end{equation}
Let $h$ be the least power of two at least $H_0r$ and let
$k=Lh$. Then $H_0Lr\le k<2H_0Lr$, so take $C=H_0L$.
Moreover $M=k/p=2^Ah$ is a power of two.

Divide $[k]$ into $h$ ordered chunks of size $L$. In each chunk,
independently choose a uniformly random permutation and partition
the permuted positions into consecutive $p$-tuples. Fix one term
$T$ with exceptional set $B$ of size at most $b_0r$.
At least $h-b_0r$ chunks are clean, meaning they avoid $B$.
Within a clean chunk, color coordinate $i$ by its vector of
coefficients in the $K_0$ affine observations. Since there are at
most $L/p$ colors, one color occurs at least $p$ times. At least
one permutation places $p$ positions of this color into the same
$p$-tuple, so this event has probability at least $1/Q$.

When a monochromatic $p$-tuple is identified to a new bit $u$, the
coefficient of $u$ in each affine observation is the sum of $p$
equal coefficients, which is zero in $\Fp$. The selector is also
independent of $u$, since the chunk is clean. Thus $T$ omits $u$.
By independence across chunks, the probability that a fixed term
gets no such tuple is at most
\[
 (1-1/Q)^{h-b_0r}\le
 \exp(-(h-b_0r)/Q)
 \le \exp(-(a_0+2)r).
\]
A union bound over at most $e^{a_0r}$ terms makes the probability
of any failure at most $e^{-2r}<1$. The desired partition exists.

\par\smallskip\noindent\emph{Quantifiers and the probability calculation.}
The coefficient vectors determining the coloring may depend on the
chosen term and on its clean chunk.  This causes no difficulty:
for each such coloring, the pigeonhole principle finds one set of
$p$ equal-colored positions, and at least one of the $L!$ equally
likely permutations groups those positions into a prescribed tuple.
Thus the conditional success probability in a clean chunk is
uniformly at least $1/Q$.  The permutation choices are independent
between chunks, so the exponential failure bound holds for each
\emph{fixed} term.  Only after deriving that bound do we take the
union bound over all $J$ terms.  This order of quantifiers is why
one common partition exists even though the coefficient vectors
and exceptional sets differ between terms.  Also note that
identification substitutes the same bit at all positions of a tuple,
so the relevant new coefficient really is the \emph{sum} of the old
coefficients, rather than any one individual coefficient.

\end{proof}

\begin{remark}[Why the lemma uses a short exceptional set]
An exceptional set of size $O(\log n)$ can be spread among
$O(\log n)$ chunks, leaving linearly many clean chunks when
$k\asymp\log n$ with a sufficiently large field-dependent
constant. This is why selector expansion is allowed to create
polynomially many functions. The proof does not require a
character-basis independence assumption on the Boolean cube.
\end{remark}

\section{From multiplicative ratios to a parity polynomial}\label{sec:parity}
Fix once and for all a generator $g=g_p$ of the cyclic group
$\Fp^\times=\Fp\setminus\{0\}$. For $a\in\Fp^\times$,
$\log_g(a)$ denotes the unique integer in $\{0,\ldots,p-2\}$
with $g^{\log_g(a)}=a$. All discrete logarithms below use this
same generator; they are used only to describe a finite-valued
function, not as an algorithmic operation.
For $p>3$, multiplication in $\Fp^\times$ cannot be converted to
an XOR of negative-sign indicators factor by factor. Instead, the
$2$-primary part of the cyclic group permits a bounded-degree parity
expansion, as used in the general-field cubic theorem of
Fu--Fu~\cite[Section~15.4, Lemmas~38--39]{FuFu2026}. We give the details because the
quartic argument uses \emph{ratios} of two outside sections.

For $p=3$, products of signs are already XORs of Boolean
sign indicators.  When $p>3$, a nonzero factor may take more than two
values, so we instead retain the relevant binary digit of its discrete
logarithm in the cyclic group $\mathbb F_p^\times$.  Lucas's theorem
extracts that bit, and Vandermonde's identity bounds the number of
factors involved in each term.

\begin{lemma}[Lucas--Vandermonde parity extraction]\label{lem:lucas}
Let $p\ge3$ be an odd prime, use the fixed generator $g$
of $\Fp^\times$ defined above, and write
\begin{equation}\label{eq:2part}
 p-1=2^v w,\qquad w\text{ odd},\qquad
 v=v_2(p-1)\ge1,\qquad\Delta=2^{v-1}.
\end{equation}
Here $v_2(a)$ is the largest exponent of $2$ dividing a positive
integer $a$. Suppose $V_1(z),\ldots,V_m(z)$ are nonvanishing
$\Fp$-valued functions on a Boolean cube and
\[
 \prod_{i=1}^mV_i(z)=(-1)^{b(z)},\qquad b(z)\in\F_2.
\]
Choose $u_i(z)\in\{0,1,\ldots,2^v-1\}$ to be the discrete
logarithm of $V_i(z)$ with base $g$, reduced modulo $2^v$.
Then, as a Boolean function with arithmetic in $\F_2$,
\begin{equation}\label{eq:lucas}
 b(z)=\binom{\sum_{i=1}^m u_i(z)}{\Delta}\bmod 2
 =\sum_{a_1+\cdots+a_m=\Delta}
     \prod_{i=1}^m\left(\binom{u_i(z)}{a_i}\bmod 2\right).
\end{equation}
Each nonzero product term in the expansion involves at most
$\Delta$ factors with $a_i>0$. The number of weak compositions is
$\binom{m+\Delta-1}{\Delta}\le(m+\Delta)^\Delta$.
\end{lemma}
\begin{proof}
The multiplicative identity gives
$\sum_i\log_gV_i(z)\equiv((p-1)/2)b(z)\pmod{p-1}$.
Reducing modulo $2^v$ and using the oddness of $w$ shows
\[
 \sum_i u_i(z)\equiv 2^{v-1}b(z)=\Delta b(z)
 \pmod{2^v}.
\]
For any nonnegative integer $T$, Lucas's theorem modulo two
\cite{Lucas1878,Fine1947}
identifies $\binom{T}{2^{v-1}}\bmod2$ with the $(v-1)$st
binary digit of $T$, so the first identity follows. The ordinary
integer Vandermonde identity
$\binom{\sum_i u_i}{\Delta}
 =\sum_{\sum_i a_i=\Delta}\prod_i\binom{u_i}{a_i}$
then gives the second after reduction modulo two.
Every positive $a_i$ contributes at least one to the total
$\Delta$, so at most $\Delta$ such indices can occur.
The count of weak compositions is elementary.

\par\smallskip\noindent\emph{Why reducing the logarithms is harmless.}
For a nonnegative integer $T$, the parity of $\binom T{2^{v-1}}$
depends only on $T\bmod 2^v$: changing higher binary digits cannot
change the digit in position $v-1$.  Therefore we may replace each
integer logarithm by its residue $u_i\in\{0,\ldots,2^v-1\}$
without affecting the first equality.  In the second equality,
all binomial coefficients are the ordinary integer binomial
coefficients before reduction modulo two, and are interpreted as
zero if $a_i>u_i$.  This makes Vandermonde's identity valid
pointwise even when the sum of the $u_i$ exceeds $p-1$.
For $m\ge1$, stars and bars gives exactly
$\binom{m+\Delta-1}{\Delta}$ weak compositions of $\Delta$;
the displayed upper bound avoids the factorial denominator
because only a coarse count is needed later.

\end{proof}

\begin{remark}[The constant $\Delta$ for small primes]\label{rem:Delta-small}
For $p=3$ we have $p-1=2$ and $\Delta=1$, so the exponent is the
ordinary XOR of the factor sign bits.  For $p=5$, $p-1=4$ and
$\Delta=2$: if the sum of the reduced logarithms is congruent to $2b$
modulo four, its second binary digit is $b$, and
$b=\sum_i\binom{u_i}{2}+\sum_{i<j}u_iu_j\pmod2$, a sum of one-factor
and two-factor terms.  For $p=7$, $p-1=6$ and $\Delta=1$, so
multiplication is again a single parity sum after projection to the
$2$-primary quotient.  In every case the number of factors in each
Boolean summand is the field-dependent constant $\Delta$, independent of
the input length.
\end{remark}

The obstruction requires comparing the same
factor on two outside assignments, not merely understanding either
section separately.  A short matching cover eliminates all retained
quartic monomials after conditioning.  The cubic theorem can then be
applied to both nonvanishing sections, and the ratio is still observed
by only finitely many affine forms.

\begin{lemma}[Selector expansion for light-factor ratios]
\label{lem:ratio-selector}
Fix $K\subseteq[n]$ with $|K|=k$, two outside assignments
$y_0,y_s$, and a quartic factor $P_i$ such that the quartic-support
hypergraph $H_i[K]$ has a maximal matching of fewer than $r$ edges.
Let $B_i$ be the union of that matching, so $|B_i|<4r$.
For each $a\in\{1,\ldots,\Delta\}$ the Boolean function
\begin{equation}\label{eq:phi}
\begin{aligned}
 \phi_{i,a}(z_K)&=\binom{u_i(z_K)}a\bmod2,
 &u_i(z_K)&\in\{0,\ldots,2^v-1\},\\
 u_i(z_K)&\equiv
 \log_g\!\left(\frac{P_i(x_K,y_0)}{P_i(x_K,y_s)}\right)
 &&\pmod{2^v}.
\end{aligned}
\end{equation}
has an expansion into at most $2^{|B_i|}$
selector--affine-observed terms, each using exceptional set $B_i$
and at most $2R_p$ affine observations.
\end{lemma}
\begin{proof}
Maximality makes $B_i$ a hitting set for all quartic supports of
$P_i$ lying in $K$. Fix an assignment $e\in\{0,1\}^{B_i}$.
At either outside assignment, and after fixing the coordinates in
$B_i$, the remaining section is a polynomial function of degree
at most three. Indeed, the only retained monomials of degree four
come from supports entirely contained in $K$; all such supports
meet $B_i$, so none remains quartic after the selector is fixed.
The two restricted sections remain nonzero on the sign cube.

By \cref{thm:cubic}, each restricted section depends on at most
$R_p$ affine observations of the other retained variables. Their
quotient is a function of the combined list of at most $2R_p$
affine observations. Taking a discrete logarithm, reducing modulo
$2^v$, and applying the finite map
$u\mapsto\binom ua\bmod2$ preserve this bounded-observation
property. Thus for a lookup function $H_e$,
\[
 \phi_{i,a}(z_K)=\sum_{e\in\{0,1\}^{B_i}}
 \I[z_{B_i}=e]H_e(A_{e,1}(z_{K\setminus B_i}),\ldots,
                 A_{e,2R_p}(z_{K\setminus B_i}))
 \quad\text{in }\F_2.
\]
Only one selector is active at a given input, so this is an exact
identity. There are $2^{|B_i|}$ terms.

\par\smallskip\noindent\emph{Nonvanishing and the change of coordinates.}
Every full factor $P_i$ is nonzero at every sign assignment,
since their product is the sign-valued target.  Hence fixing
outside variables and then any assignment of $B_i$ cannot introduce
zeros, so each denominator in the ratio is legitimate.
The two applications of the cubic theorem can yield entirely
different affine forms; we concatenate their lists rather than
assuming any common structure.  Composing those forms with
$x_j=1-2z_j$ retains affinity over $\Fp$.
For each fixed selector value $e$, taking the quotient and then the
binomial digit defines an ordinary lookup table on the at most
$p^{2R_p}$ possible observation vectors.  No polynomial-degree
bound for this lookup table is needed, because the clustering lemma
uses only the number of affine observations.

\end{proof}

Clustering is applied to a \emph{sum} of Boolean
terms, so we must control its entire expansion rather than individual
ratios.  Since the fixed field contributes only the constant
$\Delta=2^{v_2(p-1)-1}$, each Vandermonde summand involves at most
$\Delta$ light factors.  This makes the total number of selectors
polynomial in $n$ when the overall occurrence cost is below $n^5$.

\begin{lemma}[Bounded-size parity expansion for all light factors]
\label{lem:term-count}
Let $I$ be a family of at most $m$ quartic factors, each with a vertex
cover $B_i\subseteq K$ of size less than $4r$ for its retained
quartic supports. Suppose their ratios at two outside assignments
multiply to $(-1)^{b(z_K)}$. Then $b$ is the sum in $\F_2$ of
at most
\begin{equation}\label{eq:J}
 J\le (m+\Delta)^\Delta 2^{4r\Delta}
\end{equation}
selector--affine-observed terms. Each term has an exceptional
set of size less than $4r\Delta$ and uses at most
$2R_p\Delta$ affine observations.
\end{lemma}
\begin{proof}
Apply \cref{lem:lucas} to the $|I|\le m$ ratios.
The weak-composition count for $|I|$ variables is at most the
corresponding count for $m$ variables. For each weak composition $(a_i)$ of $\Delta$, its nontrivial
term is a product of at most $\Delta$ functions $\phi_{i,a_i}$.
Expand those functions by \cref{lem:ratio-selector}.
There are at most $2^{4r\Delta}$ choices of their selector
assignments. If two selectors disagree on an overlapping
coordinate, the resulting product is zero and can be discarded.
Otherwise their conjunction is one selector on the union of the
exceptional sets, whose size is less than $4r\Delta$.
After fixing that selector, the product of the lookup functions
is a lookup of at most $2R_p\Delta$ affine forms; coefficients
on the fixed exceptional coordinates are absorbed into the
constant terms. Summing over all weak compositions yields
\eqref{eq:J} and the stated observation and selector budgets.

\par\smallskip\noindent\emph{More precise selector count.}
For one weak composition, write $J_+=\{i:a_i>0\}$.
Since $\sum_i a_i=\Delta$, we have $|J_+|\le\Delta$.
The product of the selector expansions over $i\in J_+$ has at most
\[
 \prod_{i\in J_+}2^{|B_i|}
 =2^{\sum_{i\in J_+}|B_i|}<2^{4r\Delta}
\]
raw summands.  For a consistent tuple of selector assignments,
the conjunction specifies exactly one assignment on
$B=\bigcup_{i\in J_+}B_i$.  The remaining lookup is a function
of the concatenated affine observations, even if distinct terms
share an affine form.  A contradictory tuple contributes identically
zero and needs not be represented.  Thus the budget is an upper
bound \emph{before} any cancellation among Boolean summands; such
cancellations can only reduce the final number of terms.

\end{proof}

\section{The modular full-parity obstruction}\label{sec:targetparity}
For $b:\{0,1\}^M\to\F_2$, define
\begin{equation}\label{eq:Pi}
 \Pi_M(b)=\sum_{u\in\{0,1\}^M}b(u)\pmod2.
\end{equation}
This is the coefficient of $u_1\cdots u_M$ in the unique
multilinear representation over $\F_2$. It is linear, and it
vanishes if $b$ is independent of any input coordinate, because
all values then occur in equal pairs.

The clustering lemma gives a vanishing
full-parity coefficient on the algebraic side.  We therefore need a
specific nonvanishing coefficient on the target side.  For a
power-of-two number of surviving coordinates, all interior binomial
coefficients vanish modulo two, leaving just two endpoint weights.

\begin{lemma}[Odd parity after $p$-tuple identification]
\label{lem:targetparity}
Let $p\ge3$ be odd and $q>1$ be an integer that is not a
power of two, with $\gcd(p,q)=1$, and let
$M=2^a$ for an integer $a\ge0$. There is a nonzero residue
$s\in\Z/q\Z$ such that the Boolean function
\begin{equation}\label{eq:target-two}
 b_{p,q,M,s}(u)=\I[q\mid p\wt(u)]+\I[q\mid p\wt(u)+s]
 \qquad\text{(addition in $\F_2$)}
\end{equation}
satisfies $\Pi_M(b_{p,q,M,s})=1$.
\end{lemma}
\begin{proof}
Since $M$ is a power of two, $(1+z)^M=1+z^M$ over
$\F_2$. Thus $\binom Mt$ is even for $0<t<M$. For each
residue $a_0\in\Z/q\Z$,
\[
 \Pi_M\bigl(\I[q\mid p\wt(u)+a_0]\bigr)
 =\sum_{t=0}^M\binom Mt\I[q\mid pt+a_0]
 \equiv\I[q\mid a_0]+\I[q\mid pM+a_0]\pmod2.
\]
Because $q$ has an odd prime divisor and is coprime to $p$,
$q$ cannot divide $pM=p2^a$. Therefore the parity at $a_0=0$ is one.
Since $q\ge3$, there is a residue class $s$ other than $0$ and
$-pM$ modulo $q$. For that $s$, both endpoint
indicators vanish. Adding the two values gives parity one.

\par\smallskip\noindent\emph{Existence of the shift.}
The condition that $q$ is not a power of two means that it has an
odd prime divisor $\ell$.  Since $\gcd(p,q)=1$, this divisor cannot
be $p$; and because $M$ is a power of two, it cannot divide $M$.
Hence $pM\not\equiv0\pmod q$, and the two forbidden residues
$0$ and $-pM$ are distinct.  There are at least three residues
modulo $q$, so we can choose $s$ outside this two-element set.
The endpoint calculation then gives one for the unshifted predicate
and zero for the shifted predicate.  All of these calculations
are in $\F_2$: the number of inputs of a given weight is first
counted by $\binom Mt$, and its parity is then taken.

\end{proof}

\begin{example}[The field and the target play different roles]
Take coefficient field $\F_5$, target $q=3$, and $M=8$.
Then $pM=40\equiv1\pmod3$, so $s=1$ is the residue distinct
from $0$ and $-pM\equiv2\pmod3$. The full parity of
$\I[3\mid5\wt(u)]+\I[3\mid5\wt(u)+1]$ is one, regardless of the
particular $5$-tuple clustering partition.
\end{example}

Odd target modulus is convenient for the main
presentation, but the parity computation actually needs only an odd
factor in $q$.  We spell out the extension because the mixed-modulus
correlation theorem already covers every coprime pair of moduli.

\begin{corollary}[Even modular targets with an odd factor]
\label{cor:even-moduli}
The general-field quartic proof of \cref{thm:quartic}, the
characteristic-three proof of \cref{thm:three}, and the
direct fixed-degree argument of \cref{thm:direct} remain valid
with the same exponents for any fixed \emph{even} target
modulus $q$ having an odd factor, provided $\gcd(p,q)=1$.
As in the odd-target case, the fifth-power statements remain
conditional on their new proof steps.
\end{corollary}
\begin{proof}
The correlation estimate \cref{thm:corr} is valid for
arbitrary coprime moduli. The only use of oddness in the
remaining quartic proof is the full-parity obstruction,
\cref{lem:targetparity}; it holds exactly when $q$ is not a
power of two (under the coprimality hypothesis), as verified
in its proof. All other steps are unchanged.

\par\smallskip\noindent\emph{Dependence on the modulus.}
The proof of the calibrated forcing proposition uses the target
modulus only through the two outside Hamming-weight classes and
\cref{lem:targetparity}.  A fixed even modulus with an odd divisor
has at least three residue classes, and its coprimality with $p$
ensures that the same endpoint calculation applies.  The
correlation input already allows this modulus.  The occurrence
counting and the independent-set or four-shadow reductions do not
refer to the parity of $q$ at all.  This checks each place where the
original odd-modulus assumption is used.

\end{proof}

\section{Forcing a large matching in every retained set}
\label{sec:forcing}
The next proposition is the essential new general-field step.
Only the two external inputs are assumed; there is no use of the
characteristic-three quartic exchange lemma.

This is the central bridge from the algebraic method
to combinatorics.  We show that every small retained set must contain
many pairwise disjoint quartic supports from \emph{one light factor}.
If not, all light factors would reduce to bounded-observation terms,
contradicting the modular target's full-parity coefficient.

\begin{proposition}[Calibrated matching alternative]
\label{prop:force}
Fix $p,q$ as in \cref{thm:quartic}. For all sufficiently large
$n$, there are integers
\[
 r=\lceil\ln n\rceil,\qquad
 k=\Theta_{p,q}(\ln n),\qquad
 t=\Theta_{p,q}\bigl(n/(\log n)^3\bigr),
\]
with $4r\le k\le n/2$ and $k/p$ a power of two, such that
for every quartic product of total cost $S<n^5$ and every
$k$-set $K\subseteq[n]$, one of the factors with
$s_i<S/t$ has an $r$-edge matching of quartic supports
contained in $K$.
\end{proposition}
\begin{proof}
Fix the field-dependent constants $R_p$ and $\Delta$ from
\cref{thm:cubic,eq:2part}. Put
\begin{equation}\label{eq:fixed-budgets}
 K_0=2R_p\Delta,\qquad b_0=4\Delta,
 \qquad \Gamma=(7+4\log2)\Delta+2.
\end{equation}
Choose $r=\lceil\log n\rceil$. Apply
\cref{lem:cluster} with $a_0=\Gamma$, $b_0$ as above,
and observation budget $K_0$; denote by $k$ the prescribed size
from that lemma. Increasing its constant $C$ if needed,
$4r\le k\le n/2$ for large $n$, and
\begin{equation}\label{eq:k-range}
 k=\Theta_{p,q}(r),\qquad M=k/p\text{ is a power of two}.
\end{equation}
Define the heavy-factor budget by
\begin{equation}\label{eq:t-def}
 t=\left\lfloor\frac{\eta_4 n}
 {16(\log p)(k+1)^3}\right\rfloor.
\end{equation}
The constant $\eta_4>0$ is the degree-four correlation exponent
fixed in \cref{sec:calibration}.
For large $n$, this integer satisfies
\begin{equation}\label{eq:t-bounds}
 1\le c_{p,q}\frac{n}{r^3}\le t\le n,
\end{equation}
for a suitable fixed $c_{p,q}>0$; in particular $t\to\infty$.

Absorb constant factors into other factors as discussed after
\cref{def:cost}, so that $m\le S$. Define the heavy family by
$s_i\ge S/t$ and the light family $I$ by $s_i<S/t$.
Since the costs sum to $S$, there are at most $t$ heavy factors.
The definition of $t$ ensures
\[
 t(k+1)^3\log p\le\eta_4 n/16
 \quad\text{and}\quad
 t(k+1)^3\log p+\log(q-1)<\eta_4(n-k)
\]
for sufficiently large $n$. Thus \cref{prop:calibration}
can be applied to the heavy family on any given $K$.

Assume, toward a contradiction, that \emph{none} of the light
factors has an $r$-edge matching inside $K$. For each light
factor $i$, take a maximal matching in $H_i[K]$; let $B_i$ be
its union. Then $|B_i|<4r$, and $B_i$ intersects every
quartic support lying entirely inside $K$.

Let $s\pmod q$ be the residue supplied by
\cref{lem:targetparity} for $M=k/p$. Apply calibration with
residues $0$ and $s$, obtaining outside assignments $y_0,y_s$
at which every heavy factor has the same retained function.
Because these functions are nowhere zero, dividing the two exact
product identities cancels all heavy factors and gives
\begin{equation}\label{eq:ratio-identity}
 \prod_{i\in I}\frac{P_i(x_K,y_0)}{P_i(x_K,y_s)}
 =(-1)^{\I[q\mid\wt(z_K)+\wt_-(y_0)]+
        \I[q\mid\wt(z_K)+\wt_-(y_s)]},
\end{equation}
where the exponent is taken modulo two.

By \cref{lem:ratio-selector,lem:term-count}, the Boolean exponent
on the right of~\eqref{eq:ratio-identity} is the sum over $\F_2$
of at most
\[
 J\le(m+\Delta)^\Delta 2^{4r\Delta}
\]
selector--affine-observed terms with exceptional sets of size
less than $4r\Delta$ and at most $2R_p\Delta$ observations each.
Since $m\le S<n^5$, for all sufficiently large $n$,
$\log(m+\Delta)\le6r$, hence
\begin{equation}\label{eq:Jgamma}
 \log J\le(6+4\log2)\Delta r<\Gamma r.
\end{equation}
The simultaneous clustering lemma \cref{lem:cluster} therefore
provides one partition of $K$ into $p$-tuples on which every
selector term is independent of at least one of the $M$ new
Boolean variables. The full parity~\eqref{eq:Pi} of each such
term is zero, and the full parity of their sum is zero.

Under this partition each retained negative-sign bit occurs in
a tuple of size $p$, so the retained Hamming weight becomes
$p\wt(u)$ for the new input $u\in\{0,1\}^M$.
The two calibrated outside assignments have weights congruent to
$0$ and $s$ modulo $q$. Thus the exponent on the right of
\eqref{eq:ratio-identity} becomes precisely
$b_{p,q,M,s}(u)$ from~\eqref{eq:target-two}.
Its full parity is one by \cref{lem:targetparity}, contradicting
the zero full parity of its selector-term expansion.

Consequently some light factor has an $r$-edge matching inside
$K$. Since $K$ was arbitrary, the conclusion holds for every
retained $k$-set.

\par\smallskip\noindent\emph{Checks on the numerical budgets.}
Since $k\asymp r$ and $r=\lceil\ln n\rceil$, the denominator
$(k+1)^3$ is $\Theta(r^3)$ and the floor in the definition of $t$
changes the bound $t=\Theta(n/r^3)$ only by a fixed factor once
$n/r^3\to\infty$.  Also $k=o(n)$ and $\log(q-1)$ is fixed,
so $\eta_4 n/16+\log(q-1)<\eta_4(n-k)$ for large $n$.
The upper estimate on $J$ uses the global bound on the number of
nonconstant factors, $m\le S$, rather than the number of light
factors: using a larger count makes the estimate uniform over the
choice of $K$.  The proof is by contradiction for each fixed $K$;
no common outside assignments or common partition are required
between different retained sets.  Only $k,t,r$ must be chosen once.

\end{proof}

\section{Matching-incidence counting and the fifth power}
\label{sec:count}
\begin{definition}[Unions of disjoint quartic supports]
Let $I$ be a set of indices of quartic factors, and let
$\mathcal U_r(I)$ be the family of $4r$-element sets $U\subseteq[n]$
which are the union of some $r$ pairwise disjoint quartic supports
of a \emph{single} factor indexed by $I$.
\end{definition}

Once every retained $k$-set contains a matching
union, the union family must be large globally.  Double-counting
pairs $(U,K)$ gives the required expansion factor $(n/k)^{4r}$,
without assuming anything about overlaps between different factors.

\begin{lemma}[Incidence lower bound]\label{lem:incidence}
Suppose each $k$-element subset of $[n]$ contains a member of
$\mathcal U_r(I)$, with $4r\le k\le n$. Then
\begin{equation}\label{eq:incidence}
 |\mathcal U_r(I)|\ge
 \frac{\binom nk}{\binom{n-4r}{k-4r}}
 =\frac{\binom n{4r}}{\binom k{4r}}.
\end{equation}
\end{lemma}
\begin{proof}
Count incident pairs $(U,K)$ with
$U\in\mathcal U_r(I)$, $K\in\binom{[n]}k$, and $U\subseteq K$.
Every $K$ contains at least one such $U$, giving at least
$\binom nk$ pairs. Every fixed $U$ is contained in exactly
$\binom{n-4r}{k-4r}$ choices of $K$. Dividing gives the first
inequality; the displayed equality follows from binomial
identities.

\par\smallskip\noindent\emph{The binomial-ratio identity.}
Both displayed fractions equal
\[
 \frac{n!\,(k-4r)!}{k!\,(n-4r)!}.
\]
The first expression records the number of supersets of a fixed
union, while the second records the proportion of $4r$-subsets
of a $k$-set among all $4r$-subsets of $[n]$.  The argument
requires only that at least one union lies in each $K$; the
number of such unions in a particular $K$ may vary and is not
assumed to be independent of $K$.

\end{proof}

An upper bound on the number of matching unions comes
from charging each union to a family of $r$ supports in a single
factor.  The supports are chosen without order, and each quartic
support requires at least four original occurrences.  Both choices
are quantitatively significant when $r$ grows logarithmically.

\begin{lemma}[Unordered matching-moment upper bound]
\label{lem:moment}
For any collection $I$ of quartic factors with quartic support
counts $h_i$ and original costs $s_i$,
\begin{equation}\label{eq:moment}
 |\mathcal U_r(I)|\le\sum_{i\in I}\binom{h_i}{r}
 \le\sum_{i\in I}\left(\frac{e\,s_i}{4r}\right)^{r}.
\end{equation}
\end{lemma}
\begin{proof}
Choose for each $U\in\mathcal U_r(I)$ one factor $i$ and one
$r$-element set of pairwise disjoint quartic supports of $H_i$ whose
union is $U$. The union recovers $U$ from the pair, so this assignment is
injective into the set of pairs ($i\in I$, $r$-subset of $H_i$), which has
$\sum_i\binom{h_i}r$ elements. Use $\binom hr\le(eh/r)^r$. Each support
$A\in H_i$ has $c_{i,A}\ne0$ in the multilinear representative, hence
comes from at least one original monomial with at least four
occurrences, and distinct supports come from distinct original monomials;
therefore $4h_i\le s_i$. The lemma invokes no unit identity and holds over
every coefficient field. (Counting unordered $r$-subsets, rather than ordered $r$-tuples,
is what retains the factor $1/r!$.)

\par\smallskip\noindent\emph{Why occurrences pay for distinct supports.}
For each canonical quartic support $A$ with nonzero coefficient,
there must exist an original monomial whose exponent vector reduces
to $A$ on the sign cube.  An original monomial cannot reduce to two
different canonical supports, so distinct $A$ can be charged to
distinct original monomials.  If a monomial reduces to a set of
cardinality four, it must contain at least four variable
appearances, counted with multiplicity.  Thus $4h_i\le s_i$
even when the original expression contains repeated powers or
cancellations.  If $h_i<r$, its binomial coefficient is zero;
otherwise $r!\ge(r/e)^r$ gives
$\binom{h_i}r\le h_i^r/r!\le(eh_i/r)^r$.

\end{proof}

\begin{proof}[Proof of \cref{thm:quartic}]
Fix $p,q$ and take the parameters $r,k,t$ from
\cref{prop:force}. If $S\ge n^5$, then
$S\ge n^5/(\log(2+n))^6$, so the claimed lower bound is
immediate after adjusting its constant. It suffices to consider
$S<n^5$. In particular $S\ge1$, since the target is nonconstant
for large $n$.

Let $I$ be the light factors, i.e. those with $s_i<S/t$.
By \cref{prop:force}, every $k$-set contains the union of an
$r$-matching in some light factor. Thus \cref{lem:incidence}
shows
\begin{equation}\label{eq:Ulower}
 |\mathcal U_r(I)|\ge\frac{\binom n{4r}}{\binom k{4r}}.
\end{equation}
On the other hand, since $s_i<S/t$ for $i\in I$,
\begin{equation}\label{eq:lightmoment}
 \sum_{i\in I}s_i^r
 \le\left(\frac St\right)^{r-1}\sum_{i\in I}s_i
 \le\frac{S^r}{t^{r-1}}.
\end{equation}
Combining these two inequalities with \cref{lem:moment} gives
\begin{equation}\label{eq:countchain}
 \frac{\binom n{4r}}{\binom k{4r}}
 \le \left(\frac{e}{4r}\right)^{r}\frac{S^r}{t^{r-1}}.
\end{equation}
For $4r\le k\le n/2$,
\[
 \frac{\binom n{4r}}{\binom k{4r}}
 =\prod_{j=0}^{4r-1}\frac{n-j}{k-j}
 \ge \left(\frac{n-4r}{k}\right)^{4r}.
\]
Because $1\le t\le n$ and $r=\lceil\ln n\rceil$,
\[
 t^{(r-1)/r}=t\exp\left(-\frac{\ln t}{r}\right)
 \ge t/e.
\]
Taking $r$th roots in~\eqref{eq:countchain} yields
\begin{equation}\label{eq:final-count}
 S\ge\frac{4r}{e}\,t^{(r-1)/r}\left(\frac{n-4r}{k}\right)^4
 \ge\frac{4}{e^2}\,r\,t\left(\frac{n-4r}{k}\right)^4
 \ge c_{p,q}\,r\,\frac{n}{r^3}\left(\frac nr\right)^4
 =c_{p,q}\frac{n^5}{r^6}.
\end{equation}
Here we used the lower bound on $t$ from~\eqref{eq:t-bounds},
$k=O_{p,q}(r)$, and $n-4r\ge n/2$ for sufficiently large $n$.
Finally $r=\Theta(\log(2+n))$, proving
\eqref{eq:quartic-main}.

\par\smallskip\noindent\emph{Where the exponent five comes from.}
The incidence count supplies one factor approximately
$(n/k)^{4r}$.  Taking its $r$th root yields $(n/k)^4$.
The light-factor moment bound contributes $t^{(r-1)/r}$,
and the unordered matching count contributes an additional factor
$r$.  After substituting $t\asymp n/r^3$ and $k\asymp r$,
these factors multiply as
\[
 r\cdot\frac{n}{r^3}\cdot\left(\frac nr\right)^4
 =\frac{n^5}{r^6}.
\]
This calculation uses $r\ge1$ and $n-4r\ge n/2$;
no use is made of pair-exchange or a multiplicity claim for a fixed
matching union.  It also explains why a bound with $t=O(1)$ would
not provide the same power of $n$.

\end{proof}

\begin{remark}[Accounting for each logarithm]
The heavy factor coefficient map has $\Theta(k^3)$ coordinates
per factor, so the correlation argument permits
$t=\Theta(n/k^3)$ heavy factors. The matching-incidence estimate
contributes $(n/k)^4$, and counting unordered matchings contributes a
factor $r$ (the $r$th root of $1/r!$ up to $e$). Since the simultaneous
clustering requires $k=\Theta(\log n)$, the product is
$n^5\cdot r/(r^3\cdot r^4)=n^5/(\log n)^{6}$.
No unproved factorial matching multiplicity is used in this general
odd-prime-field derivation.
\end{remark}

\section{Lifting to all bounded degrees}\label{sec:lifting}
The degree-lifting step is independent of the special properties of
prime fields. For completeness we prove the independent-set form
of the reduction (compare~\cite[Section~14]{FuFu2026}), then solve the power-logarithm recurrence.

For comparison with the direct extension, we
record the traditional degree-reduction method.  Avoiding all
$(j+1)$-supports of the factors kills the highest functional degree.
A simple random subset followed by one deletion per surviving edge
produces a large independent set with a transparent cost dependence.

\begin{lemma}[Independent-set degree reduction]\label{lem:independent}
Fix an integer $j\ge1$. There exists $\kappa_j>0$ such that
an exact degree-at-most-$(j+1)$ product with occurrence cost $S$
induces an exact degree-at-most-$j$ product on $k$ variables,
with cost at most $S$, where
\begin{equation}\label{eq:independent}
 k\ge \kappa_j\min\left\{n,
       \frac{n^{(j+1)/j}}{(S+1)^{1/j}}\right\}.
\end{equation}
The unused variables are set to $+1$, so the restricted target is
$F_{q,k}$.
\end{lemma}
\begin{proof}
Multilinearize each factor and form the $(j+1)$-uniform
hypergraph on $[n]$ consisting of the supports of all nonzero
monomials of degree $j+1$ across the factor list. If it has $e$
distinct edges, each came from an original monomial with at least
$j+1$ charged occurrences, so $(j+1)e\le S$.
Select each vertex independently with probability $\theta$ and
delete one selected vertex from each hyperedge fully retained.
The expected number of surviving vertices is at least
\begin{equation}\label{eq:randomIS}
 n\theta-e\theta^{j+1}.
\end{equation}
Choose
$\theta=\min\{1,(n/(2(j+1)(e+1)))^{1/j}\}$.
If $\theta<1$, then
$e\theta^j\le n/[2(j+1)]$ and the expression in
\eqref{eq:randomIS} is at least $n\theta/2$.
If $\theta=1$, then $e+1\le n/[2(j+1)]$ and the expression is
at least $n/2$. Thus some independent set has the size asserted
in~\eqref{eq:independent}, after adjusting the constant.
Fixing every other input to $+1$ kills the top degree, cannot
increase original occurrence cost, and adds no negative signs
in the target's Hamming weight. This gives the reduction.

\par\smallskip\noindent\emph{Why the deletion bound is valid.}
For a selected vertex set $R$, delete at most one vertex from each
edge fully contained in $R$.  At most as many vertices are deleted
as there are such edges, even if different edges nominate the same
vertex.  The remaining set is independent: otherwise an edge
surviving wholly inside it would have been a fully selected edge
from which we deleted a vertex.  The expected selected-set size is
$n\theta$, while each edge is fully selected with probability
$\theta^{j+1}$, giving \eqref{eq:randomIS}.
When $\theta<1$, the expression
$n\theta-e\theta^{j+1}$ is at least
$n\theta(1-1/[2(j+1)])\ge n\theta/2$.
The choice of $\theta$ makes $n\theta$ a fixed positive multiple
of the minimum in \eqref{eq:independent} after using
$e\le S/(j+1)$.  One therefore obtains the claimed $k$ by
averaging without needing a deterministic construction of the set.

\end{proof}

The restriction lemma gives a lower bound at
degree $j+1$ by balancing two possibilities: either the independent
set is large enough to invoke the degree-$j$ theorem, or the original
cost must already be large.  The next proposition solves this balance
for both the polynomial power and the logarithmic loss.

\begin{proposition}[One-step recurrence for polynomial and logarithmic exponents]
\label{prop:recurrence}
For fixed $j\ge4$, suppose
$L_j^{(p,q)}(n)\ge c n^a/(\log(2+n))^b$ for all large $n$,
with $a>1$ and $b\ge0$. Then
\begin{equation}\label{eq:recurrence}
 L_{j+1}^{(p,q)}(n)
 =\Omega_{p,q,j}\left(
 \frac{n^{a'}}{(\log(2+n))^{b'}}\right),\quad
 a'=\frac{(j+1)a}{j+a},\quad b'=\frac{jb}{j+a}.
\end{equation}
\end{proposition}
\begin{proof}
The independent-set lemma yields a threshold alternative:
for any $k\le c_jn$, either $S\ge L_j^{(p,q)}(k)$ or
$S\ge c'_j n^{j+1}/k^j$. Indeed, if the second inequality
fails, \cref{lem:independent} gives an independent set of at
least $k$ vertices; restricting further to exactly $k$ variables
produces a degree-$j$ representation of cost at most $S$.
Choose
\[
 k=\left\lfloor
 n^{\frac{j+1}{j+a}}
 (\log(2+n))^{\frac{b}{j+a}}
 \right\rfloor.
\]
Since $a>1$ is fixed, $k\to\infty$ and $k=o(n)$.
Also $\log(2+k)=\Theta(\log(2+n))$.
The first alternative gives
$S\ge cn^{(j+1)a/(j+a)}/(\log(2+n))^{jb/(j+a)}$,
and the second gives the same order.
This proves the recurrence.

\par\smallskip\noindent\emph{Checking both balanced alternatives.}
Ignoring floors (which affect only constants because $k\to\infty$),
our choice of $k$ gives
\begin{align*}
 \frac{k^a}{(\log(2+k))^b}
 &\asymp
 \frac{n^{(j+1)a/(j+a)}
       (\log(2+n))^{ab/(j+a)}}{(\log(2+n))^b}\\
 &=\frac{n^{(j+1)a/(j+a)}}
         {(\log(2+n))^{jb/(j+a)}},\\
 \frac{n^{j+1}}{k^j}
 &\asymp\frac{n^{(j+1)a/(j+a)}}
               {(\log(2+n))^{jb/(j+a)}}.
\end{align*}
The independent-set lemma may give more than $k$ surviving
variables; we restrict further to exactly $k$ of them, setting
the others to $+1$, so that the resulting target is still
$F_{q,k}$.  Since $k$ is a positive power of $n$ times a
polylogarithmic factor, $\log(2+k)$ and $\log(2+n)$ are comparable.

\end{proof}

\begin{proof}[Proof of \cref{thm:all}]
The base pair is $(a_4,b_4)=(5,6)$ by \cref{thm:quartic}.
Apply \cref{prop:recurrence} repeatedly:
\begin{equation}\label{eq:ab}
 a_{j+1}=\frac{(j+1)a_j}{j+a_j},\qquad
 b_{j+1}=\frac{jb_j}{j+a_j}.
\end{equation}
Put $u_j=j/a_j$. The first recurrence is equivalent to
$u_{j+1}=u_j+1$, with $u_4=4/5$. Hence
\[
 u_d=d-4+\frac45=d-\frac{16}5,
 \qquad a_d=\frac{5d}{5d-16}.
\]
Moreover
$\frac{b_{j+1}}{a_{j+1}}
 =\frac j{j+1}\frac{b_j}{a_j}$,
so $d b_d/a_d$ is invariant. It equals
$4 b_4/a_4=24/5$ at $d=4$; hence
$ b_d=(24/5)a_d/d=24/(5d-16)$.
Substituting into the recurrence proves~\eqref{eq:all}.
For every fixed $d\ge4$ the exponent satisfies
\[
 a_d=1+\frac{16}{5d-16}>1.
\]
The improvement in the polynomial exponent over the cubic-only
baseline is strict: $5d/(5d-16)>d/(d-3)$ because
$5(d-3)>5d-16$.

\par\smallskip\noindent\emph{Solving the recurrences without hidden degree dependence.}
Substituting $u_j=j/a_j$ directly gives
\[
 u_{j+1}=\frac{j+1}{a_{j+1}}
          =\frac{j+a_j}{a_j}=u_j+1.
\]
For the logarithmic exponent,
\[
 \frac{(j+1)b_{j+1}}{a_{j+1}}
 =\frac{(j+1)jb_j/(j+a_j)}{(j+1)a_j/(j+a_j)}
 =\frac{jb_j}{a_j}.
\]
Hence both closed forms follow by induction from the single base
case $j=4$.  Because the number of inductive steps is $d-4$,
which is fixed, the product of the implicit constants can depend
on $d$ but not on $n$.

\end{proof}

\begin{remark}[Why fixed degree matters]
For each fixed $d$, the implied constants may depend on $d$.
The result is a superlinear polynomial lower bound; it is not an
exponential or superpolynomial lower bound for fixed degrees
$d\ge4$, nor a uniform statement when $d$ grows with $n$.
\end{remark}

\section{Direct extension to every fixed degree}\label{sec:direct}
The lifting argument of \cref{sec:lifting} is not the only way past degree
four. The proof of \cref{prop:force} uses the degree only in one sentence: after
fixing the vertex cover $B_i$, the section is a nonvanishing \emph{cubic}.
For a factor of functional degree at most $d$ the same conclusion holds if
the cover hits all $4$-subsets of the supports, because a monomial of the
section can survive with four free retained variables only if some $4$-subset
of its support avoids the cover. The price is a constant in the shadow count
and the replacement of $(k+1)^3$ by $(k+1)^{d-1}$ in the number of heavy
coordinates; the exponent of $n$ is unchanged.

\subsection{Four-shadows and covers}
For a factor $P=\sum_Ac_Ax_A$ (multilinear representative, functional
degree at most $d$) let $\mathcal S(P)=\{A:c_A\ne0\}$ and
\[
 \mathcal Q(P)=\left\{Q\in\tbinom{[n]}4:\ Q\subseteq A
   \text{ for some }A\in\mathcal S(P)\right\},\qquad \sigma_4(P)=|\mathcal Q(P)|.
\]

A degree-$d$ monomial may contain many different
four-subsets.  For fixed $d$, however, their number is bounded by a
constant times the number of variables in that monomial.  This
establishes that the four-shadow can still be paid for by the
original occurrence cost.

\begin{lemma}[Shadow cost]\label{lem:shadow}
If $P$ has original occurrence cost $s$, then $\sigma_4(P)\le c_ds$ with
$c_d=(d-1)(d-2)(d-3)/24$. For $d=4$, $c_4=1/4$.
\end{lemma}
\begin{proof}
A support $A$ with $a=|A|\ge4$ contains $\binom a4=a\cdot\frac{(a-1)(a-2)(a-3)}{24}\le c_da$
four-subsets, since the displayed fraction is nondecreasing in $a$ and $a\le d$.
Each support comes from at least one original monomial with at least $|A|$
occurrences, and distinct supports come from distinct original monomials, so
$\sum_{A}|A|\le s$. Supports of size less than four contribute no four-subsets.

\par\smallskip\noindent\emph{Counting supports before distinct shadows.}
The collection $\mathcal Q(P)$ is a \emph{union} of four-subsets
arising from canonical supports.  Therefore
\[
 |\mathcal Q(P)|
 \le\sum_{\substack{A\in\mathcal S(P)\\|A|\ge4}}
             \binom{|A|}{4}
 \le c_d\sum_{A\in\mathcal S(P)}|A|
 \le c_d s.
\]
The first inequality may overcount the same four-set, which is
harmless for an upper bound.  The second uses the fixed degree
bound $|A|\le d$, and the last inequality is the direct
canonical-support charge to the original monomial list.

\end{proof}

The key feature of a four-shadow is not merely its
size but its effect under restriction.  A set meeting every four-shadow
edge ensures that no original monomial retains four unassigned
coordinates.  Therefore the restricted section is cubic even if the
original degree is larger than four.

\begin{lemma}[Cover leaves a cubic section]\label{lem:cover}
Let $P$ be as above, $K\subseteq[n]$, and $B\subseteq K$ such that every
$Q\in\mathcal Q(P)$ with $Q\subseteq K$ meets $B$. For every $e\in\{\pm1\}^B$ and
every assignment $y\in\{\pm1\}^{[n]\setminus K}$, the function
$x_{K\setminus B}\mapsto P(x_{K\setminus B},e,y)$ has functional degree at most $3$.
\end{lemma}
\begin{proof}
Each monomial $c_Ax_A$ becomes, after substituting $e$ and $y$, a constant
times $x_{(A\cap K)\setminus B}$. If $|(A\cap K)\setminus B|\ge4$, then this set contains a
four-subset $Q\subseteq A\cap K\subseteq K$ with $Q\cap B=\varnothing$ and
$Q\in\mathcal Q(P)$, contradicting the hypothesis on $B$. Collecting terms
cannot raise the degree.

\par\smallskip\noindent\emph{No cancellation can revive degree four.}
The argument is applied to each canonical monomial before collecting
terms.  Every monomial that survives substitution has at most three
unfixed retained variables; adding or canceling such monomials
cannot create a monomial involving four unfixed variables.
The outside values and the assignment on $B$ are arbitrary, so the
claim holds simultaneously for every section that will later
appear in a selector expansion.  If $P$ is nonvanishing on the
full sign cube, the restriction is nonvanishing as well, a fact
used when taking its ratio with another such section.

\end{proof}

The selector expansion in the quartic
argument relied only on the existence of a cubic section after
conditioning.  Using the four-shadow cover gives precisely the same
hypothesis for arbitrary fixed degree.  We record the resulting
extension explicitly before repeating the calibrated contradiction.

\begin{lemma}[Selector expansion, degree $d$]\label{lem:ratio-selector-d}
In \cref{lem:ratio-selector} replace the hypothesis ``$H_i[K]$ has a maximal
matching of fewer than $r$ edges'' by: $\mathcal Q(P_i)\cap\binom K4$ has a maximal
family of fewer than $r$ pairwise disjoint sets, with union $B_i$ ($|B_i|<4r$);
and let $P_i$ have functional degree at most $d$. The conclusion
(at most $2^{|B_i|}$ selector--affine-observed terms, exceptional set $B_i$, at
most $2R_p$ observations) holds.
\end{lemma}
\begin{proof}
Take an arbitrary assignment $e$ to the exceptional variables
$B_i$.  Maximality of the family of disjoint shadow edges
ensures that its union $B_i$ meets every four-shadow edge in
$K$.  Applying \cref{lem:cover} independently at $y_0$ and
$y_s$ gives two polynomials on the remaining retained
variables, both of functional degree at most three.  Since the
original factor never vanishes on the full sign cube, neither
restricted section can vanish at any remaining Boolean input.

The structural input \cref{thm:cubic} expresses each section as
a lookup of at most $R_p$ affine forms.  The quotient of two
nonzero lookup values is a lookup of the union of these lists,
so requires at most $2R_p$ forms.  Taking a discrete logarithm,
reducing it modulo $2^v$, and taking the Boolean binomial bit
$\binom{u_i}{a}\bmod2$ are all finite maps of those values.
They do not introduce new affine forms.  Summing the resulting
lookups over the $2^{|B_i|}$ mutually exclusive assignments
$e$ gives exactly the selector expansion claimed in
\cref{lem:ratio-selector}, with the same budgets.

\par\smallskip\noindent\emph{The role of maximality.}
The hypothesis is about a \emph{maximal} family of disjoint
four-shadow edges, not a maximum-size matching.  If any edge
were disjoint from its union $B_i$, that edge could be appended
to the matching, contradicting maximality.  Thus the union is a
vertex cover, which is exactly the hypothesis of
\cref{lem:cover}.  No algorithm for finding a minimum vertex
cover is required.  Also, the values of $y_0,y_s$ are held fixed
throughout this argument; their only role is to define the two
nonvanishing cubic sections on each selector fiber.

\end{proof}

\subsection{The calibrated alternative and the theorem}

The central forcing proposition extends to fixed
degree $d$, but the heavy-factor calibration now records up to
$O(k^{d-1})$ coefficients per factor.  The clustering and full-parity
obstruction are unchanged once the light factors have been reduced to
cubic sections.  This is what retains the fifth power of $n$.

\begin{proposition}[Calibrated alternative, degree $d$]\label{prop:force-d}
Fix $p,q$ as in \cref{thm:quartic} and an integer $d\ge4$. For all sufficiently
large $n$ there are $r=\lceil\ln n\rceil$, $k=\Theta_{p,q,d}(r)$ with $4r\le k\le n/2$ and
$k/p$ a power of two, and
\[
 t=\left\lfloor\frac{\eta_d n}{16(\ln p)(k+1)^{d-1}}\right\rfloor
 \ \ge\ c_{p,q,d}\frac{n}{r^{d-1}},\qquad \eta_d=\eta(p,q,d),
\]
such that for every product representation of degree at most $d$ with cost
$S<n^5$ and every $k$-set $K\subseteq[n]$, some factor $P_i$ with $s_i<S/t$ has
$r$ pairwise disjoint members of $\mathcal Q(P_i)$ contained in $K$.
\end{proposition}
\begin{proof}
We give the parameter choices and contradiction explicitly; this
also identifies the only two changes from the quartic case.

\emph{Step 1: choose the clustering parameters.}
Fix $p,q,d$ once and for all and let $R_p$ be the cubic-observation
constant from \cref{thm:cubic}.  Write $p-1=2^v w$, with $w$ odd,
and put $\Delta=2^{v-1}$.  The expansion of ratios will have at most
$K_0=2R_p\Delta$ affine observations and at most $4r\Delta$
exceptional variables per term.  Set
\[
 r=\lceil\ln n\rceil,\qquad
 b_0=4\Delta,\qquad
 a_0=(7+4\ln2)\Delta+2.
\]
Apply \cref{lem:cluster} with these fixed budgets.  It chooses a
$k=\Theta_{p,q,d}(r)$ with $4r\le k\le n/2$ and
$M=k/p$ a power of two.  The clustering lemma is uniform over
\emph{all} families of at most $\exp(a_0r)$ terms on these $k$
coordinates; its eventual partition may depend on the family.

\emph{Step 2: synchronize heavy sections.}
Let $\eta_d=\eta(p,q,d)>0$ and $N_{0,d}=N_0(p,q,d)$
be the correlation constants for polynomial degree
$D_{\mathrm{poly}}=d$; these are fixed once $p,q,d$ are fixed.
For each factor, write its canonical section on a fixed
$K\in\binom{[n]}k$ as
\[
  P_i(x_K,y)=\sum_{\substack{A\subseteq K\\|A|\le d}}
                  c_{i,A}(y)x_A.
\]
The coefficient $c_{i,A}$ has outside degree at most $d-|A|$.
For $|A|=d$ this coefficient is constant, so no observation is
necessary.  All possibly nonconstant coefficients can be listed using
at most
\[
 B_d(k):=\sum_{a=0}^{d-1}\binom ka\le(k+1)^{d-1}
\]
coordinates per factor.  For the displayed inequality, encode every
subset $A$ of size $a\le d-1$ by its increasing list of elements,
padded with the symbol $0$ to length $d-1$; this gives an injection
into $\{0,1,\ldots,k\}^{d-1}$.  Each coefficient has degree at
most $d$ in the outside Boolean variables.

Choose
\[
 t=\left\lfloor\frac{\eta_d n}
 {16(\ln p)(k+1)^{d-1}}\right\rfloor.
\]
This uses the degree-$d$ correlation exponent from \cref{thm:corr}.  Since
$d$ is fixed and $k=\Theta(r)$, for sufficiently large $n$,
\[
 c_{p,q,d}\frac{n}{r^{d-1}}\le t\le n,\qquad t\ge1.
\]
Call a factor heavy if $s_i\ge S/t$.  There are at most $t$
heavy factors because their costs sum to at most $S$.  The joint
coefficient map of all heavy factors has dimension
$D_{\mathrm{obs}}\le tB_d(k)$, and by construction
\[
 D_{\mathrm{obs}}\ln p+\ln(q-1)<\eta_d(n-k),\qquad n-k\ge N_{0,d}.
\]
The proof of \cref{lem:fiber} applies unchanged to degree-$d$
coordinate maps, using \cref{thm:corr} with $D_{\mathrm{poly}}=d$ in its degree
parameter.  Hence there exist two outside assignments $y_0,y_s$
with $\wt_-(y_0)\equiv0$ and $\wt_-(y_s)\equiv s\pmod q$,
and for which every heavy factor has the \emph{same entire retained section}.
The nonzero residue $s$ is chosen from \cref{lem:targetparity}
for the already fixed $M=k/p$.

\emph{Step 3: cover the four-shadows of light factors.}
Assume for contradiction that no light factor contains $r$
disjoint members of its four-shadow within this $K$.  Choose a
maximal family of disjoint four-shadow edges for each light factor
$i$ and let $B_i\subseteq K$ be their union.  We have
$|B_i|<4r$, and maximality ensures that every four-shadow edge
in $K$ meets $B_i$.  By \cref{lem:cover}, after any assignment
$e\in\{\pm1\}^{B_i}$, the two sections
\[
 P_i(\,\cdot\,,e,y_0)\quad\text{and}\quad
 P_i(\,\cdot\,,e,y_s)
\]
have functional degree at most three on the remaining retained
variables.  They are nowhere zero because the original factors
are nowhere zero on the full sign cube.

For each $i$ and $1\le a\le\Delta$, let $\phi_{i,a}$ be the
Boolean binomial-digit function of the ratio, as in
\cref{lem:ratio-selector}.  By the cubic-observation theorem
and \cref{lem:ratio-selector-d}, each $\phi_{i,a}$ is the sum of
at most $2^{|B_i|}$ selector terms, each with at most $2R_p$
affine observations.

\emph{Step 4: cancel, expand, and cluster.}
Divide the exact product identities at $(x_K,y_0)$ and
$(x_K,y_s)$.  Heavy factors cancel pointwise, since their
sections agree and are nonzero.  Thus the light ratios multiply
to the sign
\[
 (-1)^{\I[q\mid\wt(z_K)]+
           \I[q\mid\wt(z_K)+s]}.
\]
By \cref{lem:lucas,lem:term-count}, its Boolean exponent is a
sum of at most
\[
 J\le(m+\Delta)^\Delta 2^{4r\Delta}
\]
selector--affine-observed terms.  Each term has fewer than
$4r\Delta$ exceptional variables and at most $2R_p\Delta$
affine observations.  After discarding constant factors we have
$m\le S<n^5$, and for large $n$,
\[
 \ln(m+\Delta)\le6r,\qquad
 \ln J\le(6+4\ln2)\Delta r<a_0r.
\]
Consequently a \emph{single} partition of the $k$ retained
coordinates into $p$-tuples, supplied by \cref{lem:cluster},
makes every summand independent of at least one of the
$M=k/p$ identified bits.  The full-parity functional
$\Pi_M$ therefore annihilates the sum.

\emph{Step 5: contradict the target parity.}
After identifying every bit in a $p$-tuple, the retained Hamming
weight becomes $p\wt(u)$.  The right-hand Boolean exponent is
exactly
\[
 b_{p,q,M,s}(u)=\I[q\mid p\wt(u)]
                    +\I[q\mid p\wt(u)+s]
                    \quad\text{in }\mathbb F_2.
\]
Its full-parity coefficient is one by
\cref{lem:targetparity}, because $q$ has an odd factor and
$M$ is a power of two.  This contradicts the zero coefficient
found in Step 4.  Thus at least one light factor has an
$r$-matching in its retained four-shadow.  As the choice of
$K$ was arbitrary, the conclusion holds for every $k$-set.

\par\smallskip\noindent\emph{Degree-sensitive but fixed constants.}
The map recording the heavy sections uses
$D_{\mathrm{obs}}\le tB_d(k)$ observations, each of polynomial
degree at most $d$.  It is important not to confuse this dimension
with the degree of the polynomial used inside the correlation
estimate.  The latter stays equal to $d$ even after forming
an arbitrary $\Fp$-linear combination of the observations.
Thus the correlation exponent $\eta_d$ does not deteriorate with
the number of heavy factors.  The selector stage is unchanged
because the four-shadow cover always leaves degree at most
three, independently of $d$.  These two distinct facts explain
both the denominator $(\log n)^{d+2}$ and the absence of any
$d$-dependence in the fifth-power numerator.

\end{proof}

\begin{proof}[Proof of \cref{thm:direct}]
Fix $p,q,d$ and put $r=\lceil\ln n\rceil$.  Take the parameters
$k,t$ from \cref{prop:force-d}.  If $S\ge n^5$, the claimed
bound follows immediately (after reducing the constant), so assume
$1\le S<n^5$ and let $I$ be the light-factor indices, namely
those with $s_i<S/t$.

\emph{Counting from the retained sets.}
For each $i\in I$, let $\mathfrak M_i$ be the family of all
unordered $r$-element subfamilies of the four-shadow
$\mathcal Q(P_i)$ whose members are pairwise disjoint.  For every
$\mathfrak Q\in\mathfrak M_i$, the union
$U(\mathfrak Q)=\bigcup_{Q\in\mathfrak Q}Q$ has precisely
$4r$ vertices.  By \cref{prop:force-d}, for every retained
$K\in\binom{[n]}k$ at least one pair $(i,\mathfrak Q)$ with
$i\in I$ has $U(\mathfrak Q)\subseteq K$.

Choose $K$ uniformly at random among all $k$-subsets.  The
preceding assertion says that the random variable counting the
pairs contained in $K$ is always at least one; hence its
expectation is at least one.  A fixed union $U$ of size $4r$
is contained in $K$ with probability
\[
 \frac{\binom{n-4r}{k-4r}}{\binom nk}
 =\frac{\binom{k}{4r}}{\binom n{4r}}
 =\prod_{j=0}^{4r-1}\frac{k-j}{n-j}
 \le\left(\frac{k}{n}\right)^{4r}.
\]
The last inequality holds because $k\le n$, so
$(k-j)/(n-j)\le k/n$ for every $0\le j<4r$.
By linearity of expectation and the union bound over matching
descriptions,
\begin{equation}\label{eq:shadow-expectation-revised}
 1\le\sum_{i\in I}|\mathfrak M_i|
                  \left(\frac{k}{n}\right)^{4r}
 \le\sum_{i\in I}\binom{\sigma_4(P_i)}r
                  \left(\frac{k}{n}\right)^{4r}.
\end{equation}

\emph{Charging shadows to syntactic cost.}
By \cref{lem:shadow}, $\sigma_4(P_i)\le c_ds_i$, where
$c_d=(d-1)(d-2)(d-3)/24$ depends only on the fixed degree.
The standard inequality $\binom hr\le(eh/r)^r$ applied to
\eqref{eq:shadow-expectation-revised} gives
\[
 1\le\left(\frac{e c_d}{r}\right)^r
        \left(\frac{k}{n}\right)^{4r}
        \sum_{i\in I}s_i^r.
\]
Every light cost is strictly below $S/t$, so
\[
 \sum_{i\in I}s_i^r
   =\sum_{i\in I}s_i\,s_i^{r-1}
   \le\left(\frac St\right)^{r-1}\sum_{i\in I}s_i
   \le\frac{S^r}{t^{r-1}}.
\]
Combining and taking $r$th roots yields
\begin{equation}\label{eq:direct-revised-count}
 S\ge\frac{r}{e c_d}\,t^{(r-1)/r}
                    \left(\frac nk\right)^4.
\end{equation}

\emph{Substituting the parameter sizes.}
We have $1\le t\le n$ and $r\ge\ln n$, so
\[
 t^{(r-1)/r}=t\exp\left(-\frac{\ln t}{r}\right)
 \ge t/e.
\]
Furthermore $t\ge c_{p,q,d} n/r^{d-1}$ and
$k\le C_{p,q,d}r$ for fixed positive constants.  Thus
\begin{align*}
 S&\ge\frac{r}{e^2 c_d}\cdot
         c_{p,q,d}\frac{n}{r^{d-1}}
         \left(\frac{n}{C_{p,q,d}r}\right)^4\\
  &\ge c'_{p,q,d}\frac{n^5}{r^{d+2}}
   =\Omega_{p,q,d}\!\left(
       \frac{n^5}{(\log(2+n))^{d+2}}\right).
\end{align*}
Here the last step uses $r=\Theta(\log(2+n))$.
The proof does not appeal to the exchange or factorial-matching
lemma of characteristic three, and so applies to every fixed odd
prime field covered by the external cubic input.

\par\smallskip\noindent\emph{Why multiplicities do not harm the expectation argument.}
Distinct matchings, even within the same factor, may have the
same union $U$.  We count their matching descriptions separately.
Every one of those descriptions has its $4r$-element union
contained in the random retained set with the same probability
$\binom{k}{4r}/\binom n{4r}$.  Since at least one description
is present for every $K$, the random count is at least one,
not merely positive in expectation.  Overcounting duplicated
unions therefore strengthens the upper bound on its expectation
and cannot invalidate \eqref{eq:shadow-expectation-revised}.
The factor $c_d^r$ comes from the inequality
$\sigma_4(P_i)\le c_ds_i$, which charges the at most
$\binom{a}{4}$ four-shadows of each size-$a\le d$ canonical support
to that support's $a$ variable occurrences.  For fixed $d$,
its $r$th root is the constant $c_d$.

\end{proof}

\begin{remark}[Scope of \cref{thm:direct}]
For $d=4$ this is \cref{thm:quartic}. For each fixed $d\ge5$ it improves the
polynomial exponent of the lifting bound from $5d/(5d-16)<5$ to $5$, at the price of
a larger logarithmic power; we make no uniform claim when $d$ grows with $n$: the external
constants, the clustering budget, and the threshold for ``sufficiently
large'' $n$ all depend on $d$. The method cannot give more than $n^5$: the
heavy-factor budget limits $t$ to $O(n)$ and the matching count to $(n/k)^4$. The
characteristic-three factorial refinement of \cref{sec:three} is stated for factors
whose maximal supports all have size four, and we do not extend it here, so $p=3$ has the
same bound as general $p$ for $d\ge5$. All inputs are those of \cref{thm:quartic}; in particular
the validity of \cref{thm:direct} stands or falls with the cubic theorem and the correlation estimate.
\end{remark}

\section{Sharper characteristic-three counting}\label{sec:three}
The field-general counting argument discarded all information
about how many matchings of a quartic support hypergraph can have
one fixed union. Over $\F_3$, the unit identity recovers exactly
the additional factor needed for the $\log^{-5}n$ refinement.
We include the proof to distinguish the special step from the
field-general argument.

We now exploit a feature not shared by general odd
fields.  Every nonzero field value in $\mathbb F_3$ is a sign, so a
nonvanishing factor obeys $P^2=1$ on the cube.  The top-degree
coefficient of this identity forces any two disjoint quartic supports
to admit another disjoint partition of the same eight vertices.

\begin{lemma}[Exchange of two disjoint quartic supports]
\label{lem:exchange}
Let $P:\{-1,1\}^n\to\F_3^\times$ be a functional-degree-four
polynomial and let $e,f$ be disjoint quartic supports. There is a
different unordered pair $e',f'$ of disjoint quartic supports with
$e'\cup f'=e\cup f$.
\end{lemma}
\begin{proof}
On the sign cube, every nonzero value of $P$ is $\pm1$ in
$\F_3$, so $P^2=1$. Consider the coefficient of the multilinear
monomial $x_{e\cup f}$ of degree eight in $P^2$.
A product $x_Ax_B$ with $|A|,|B|\le4$ has reduced support
$A\triangle B$. To obtain support of size eight, both monomials
must be quartic and disjoint. The unordered pair $\{e,f\}$
contributes $2c_ec_f\ne0$ to this coefficient, but the
coefficient of the same nonconstant monomial in the constant
function $1$ is zero. Thus another disjoint pair of quartic
supports partitioning $e\cup f$ must contribute.

\par\smallskip\noindent\emph{Why no lower-degree product contributes.}
For canonical monomial supports $A,B$ of size at most four,
the symmetric difference has size
$|A\triangle B|\le|A|+|B|\le8$.
Equality with $|e\cup f|=8$ therefore requires
$|A|=|B|=4$ and $A\cap B=\varnothing$.
Each \emph{unordered} disjoint pair occurs twice in the
ordered expansion of $P^2$, which gives coefficient $2c_Ac_B$.
The specified pair contributes a nonzero coefficient in
$\F_3$, and the total coefficient must vanish because
$P^2=1$.  Hence at least one other unordered disjoint
partition of the same eight vertices must occur.  Its pair
cannot equal $\{e,f\}$, so it supplies the claimed exchange.

\end{proof}

One exchange is useful, but the counting argument
needs a quantitative multiplicity statement.  Repeated exchange
produces many distinct completable edges through a fixed vertex,
and induction yields at least $r!$ unordered perfect matchings of
each union.

\begin{lemma}[Factorial matching multiplicity]\label{lem:factorial}
Let $P$ be as above. If a $4r$-element set $U$ is the union of an
$r$-matching of quartic supports of $P$, then the induced support
hypergraph on $U$ contains at least $r!$ unordered perfect
matchings, hence at least $(r!)^2$ ordered matching descriptions.
\end{lemma}
\begin{proof}
Induct on $r$. The case $r=1$ is immediate. Write a perfect
matching as $e_1,\ldots,e_r$ and fix $v\in e_1$.
One completable edge through $v$ is $e_1$. For each $j\ge2$,
apply \cref{lem:exchange} to $e_1,e_j$. In the resulting alternative
partition of $e_1\cup e_j$, exactly one edge $g_j$ contains $v$.
This edge is not $e_1$ and meets $e_j$. As the original $e_j$
are pairwise disjoint, the $g_j$ are distinct for distinct $j$.
Every $g_j$ has a completing perfect matching of $U$, obtained
by using the other new edge and all the unchanged $e_\ell$.

For each of the at least $r$ distinct completable edges through
$v$, the complement possesses a perfect matching of $r-1$
quartic supports. Applying the same induction hypothesis to
that complement gives at least $(r-1)!$ matchings for each edge.
Different edges through $v$ produce disjoint families, yielding
$r(r-1)!=r!$ unordered perfect matchings. Each can be ordered
in $r!$ ways.

\par\smallskip\noindent\emph{Why the induction counts different matchings.}
Every perfect matching of $U$ contains exactly one edge through
$v$, because the edges are disjoint and cover $U$.  Hence
families of perfect matchings with different prescribed edges
through $v$ are disjoint.  The original edge $e_1$ and the
$r-1$ exchanged edges $g_j$ provide at least $r$ such choices.
For each choice, one explicit completion proves that the remaining
$4(r-1)$ vertices admit a perfect matching; the induction
hypothesis then supplies at least $(r-1)!$ completions, not just
the one initially constructed.  Multiplying the two lower bounds
and finally ordering the $r$ edges yields $r!\cdot r!$
ordered descriptions.

\end{proof}

\begin{proof}[Proof of \cref{thm:three}]
The forcing proposition and heavy-factor budget remain valid
for $p=3$: the nonvanishing cubic structural input is the direct
Fu--Fu theorem, and $\Delta=2^{v_2(3-1)-1}=1$.
When $p=3$, every quartic factor is a unit, so the multiplicity
lemma strengthens the injection in \cref{lem:moment}: each $U$ has at least
$r!$ unordered descriptions, so $|\mathcal U_r(I)|\,r!\le\sum_i\binom{h_i}r
\le\sum_ih_i^r/r!$, that is
\begin{equation}\label{eq:three-moment}
 |\mathcal U_r(I)|(r!)^2\le\sum_{i\in I}h_i^r
 \le\frac{S^r}{t^{r-1}}.
\end{equation}
Combining this inequality with the incidence bound
\eqref{eq:incidence}, and taking $r$th roots, now gives
\[
 S\ge t^{(r-1)/r}(r!)^{2/r}
 \left(\frac{\binom n{4r}}{\binom k{4r}}\right)^{1/r}.
\]
Use $r!\ge(r/e)^r$, $t^{(r-1)/r}\ge t/e$,
and the binomial-ratio bound from \cref{sec:count} to obtain
\begin{align*}
 S&\ge \frac{t}{e^3}r^2\left(\frac{n-4r}{k}\right)^4\\
  &\ge c_q\frac{n}{r^3}\,r^2\left(\frac nr\right)^4
   =c_q\frac{n^5}{r^5}.
\end{align*}
This proves~\eqref{eq:three}. The lifting calculation has
$(a_4,b_4)=(5,5)$ and gives
$a_d=5d/(5d-16)$, $b_d=20/(5d-16)$,
which proves~\eqref{eq:three-lift}.

\par\smallskip\noindent\emph{The multiplicity charge is made factor by factor.}
A given union $U$ can arise from several light factors; choose any
one factor in which it appears.  By \cref{lem:factorial}, that factor
alone supplies at least $r!$ unordered matchings with union $U$.
Thus, after summing over all light factors, the total number of
unordered descriptions is at least $r!$ times the number of
\emph{distinct} unions.  The elementary estimate
$\binom{h_i}r\le h_i^r/r!$ contributes the second factorial in
\eqref{eq:three-moment}.  Both factorials are required for the
$r^2$ saving after taking $r$th roots; neither follows merely
from the unordered counting argument valid in every odd field.

\end{proof}

\begin{example}[Failure of quartic pair exchange when $p>3$]
\label{ex:exchange-counterexample}
Let $p\ge5$ be any prime, and let
$E=\{1,2,3,4\}$ and $F=\{5,6,7,8\}$.
Over $\Fp$ the quartic polynomial
$P(x)=1+x_E+x_F$ has only two nonzero quartic
supports, which are disjoint. Nevertheless
$P$ is nowhere zero on the sign cube: its possible
values are $-1,1,3$, all nonzero in characteristic
$p\ge5$. There is no alternative pair of quartic
supports partitioning $E\cup F$. Thus the exchange
lemma \cref{lem:exchange} is false in general over
higher odd prime fields; its use of $P^2=1$ is essential.
\end{example}

\begin{remark}[Why not replace $P^2=1$ by $P^{p-1}=1$?]
For $p>3$, the identity $P^{p-1}=1$ yields a coefficient
relation involving $p-1$ quartic supports at a time.
It does not by itself imply the pairwise exchange lemma.
The proof of the field-general fifth-power numerator avoids this
issue entirely. Proving a suitably strong general-field matching
multiplicity theorem remains a possible route to reducing its
logarithmic loss.
\end{remark}

\section{What happens in characteristic two?}\label{sec:two}
The phrase ``any prime field'' requires an explicit convention at
$p=2$. The exact signed representation problem
\eqref{eq:target}--\eqref{eq:model} does not have a meaningful
characteristic-two continuation: in $\F_2$ one has $-1=1$,
so all sign-cube inputs evaluate to the same field point and the
signed target is the constant $1$. Its occurrence complexity is
zero. Thus there cannot be a nontrivial lower bound holding for
\emph{all} prime fields in the unchanged signed model.

There is a different Boolean-algebra model over $\F_2$: use
$z\in\{0,1\}^n$, with target
$\chi_{q,n}(z)=\I[q\mid\wt(z)]\in\F_2$.
In that model it is possible to make a sharper statement, but it
is not the same theorem as \cref{thm:quartic}.

Characteristic two cannot be included merely by
changing the coefficient field, because the signed target collapses
to a constant.  For completeness, we describe a genuinely different
Boolean-indicator formulation, where a known immunity bound precludes
any exact bounded-degree product at sufficiently large input lengths.

\begin{proposition}[Characteristic-two Boolean-indicator model]
\label{prop:two}
Fix odd $q>1$ and degree $d\ge0$. For sufficiently large $n$
(in particular, for $n\ge q(d+1)$), the Boolean indicator
$\chi_{q,n}$ is not an exact product of polynomial functions over
$\F_2$ of functional degree at most $d$.
\end{proposition}
\begin{proof}
Suppose $\chi_{q,n}=\prod_iP_i$ pointwise on $\{0,1\}^n$.
Whenever $\chi_{q,n}(z)=1$, every factor equals $1$, because
multiplication in $\F_2$ is Boolean AND. Therefore
$Q_i:=P_i+1$ vanishes on every weight divisible by $q$.
In the Boolean polynomial quotient ring, $Q_i$ belongs to the
ideal generated by $1-\chi_{q,n}$.
Beck and Li~\cite{BeckLi2013} prove, for coprime coefficient and
target moduli, that every nonzero polynomial in this ideal has
degree at least
$\lfloor(n+q-1)/q\rfloor$.
When $n\ge q(d+1)$, this exceeds $d$, so each $Q_i$ must be
identically zero, and hence every $P_i$ is the constant $1$.
Their product is therefore the constant $1$, contradicting the
fact that $\chi_{q,n}$ takes value zero on every input of weight
one. The conclusion follows.

\par\smallskip\noindent\emph{The ideal membership step.}
In the Boolean quotient ring, multiplication agrees with
pointwise multiplication on $\{0,1\}^n$.  Since $Q_i$ vanishes
at every point where $\chi_{q,n}=1$, we have
$\chi_{q,n}Q_i=0$, and hence
\[
 Q_i=(1-\chi_{q,n})Q_i.
\]
This identity puts $Q_i$ in the principal ideal generated by
$1-\chi_{q,n}$, without any assumption about the factorization
of $Q_i$.  Also $\deg_{\rm fun}Q_i\le d$, because adding the
constant polynomial $1$ does not raise functional degree.
The cited immunity theorem is the sole external input in this
argument and must be read with its quotient-ring formulation.
Beck and Li work in $\mathbb F_p[x_1,\dots,x_n]/(x_i^2-x_i)$ with
$\gcd(p,q)=1$ (here $p=2$ and $q$ odd).  They prove that the immunity of
$\neg\mathrm{MOD}_q$ is exactly $\lfloor(n+q-1)/q\rfloor$, and that the
immunity of $\mathrm{MOD}_q$ is at least $\lfloor(n+1)/2\rfloor$; since
$\lfloor(n+1)/2\rfloor\ge\lfloor(n+q-1)/q\rfloor$ for $q\ge2$, the
degree bound used above holds for the ideal generated by $1-\chi_{q,n}$
whichever of the two indicators the authors call $\mathrm{MOD}_q$.
The contradiction from all $P_i=1$ is otherwise elementary.

\end{proof}

\begin{remark}[Different output alphabets]
The proposition over $\F_2$ uses the \emph{indicator} target,
not the signed output $(-1)^\chi$; the distinction changes the
representation problem. It is therefore not appropriate to combine
\cref{prop:two} with the odd-prime polynomial occurrence estimates
as if they were one uniform bound.
\end{remark}

\section{Consequences for bounded-bottom-fan-in modular circuits}
\label{sec:circuits}
This section integrates the circuit consequences of the product method
into the main development. Unlike the new quartic fifth-power estimates,
the algebraic encoding of a layered modular circuit is an elementary,
exact identity. Thus the argument separates the unconditional
\emph{transfer principle} from the conditional improvements obtained by
inserting the proposed quartic lower bound. The earlier cubic-only
transfer already appears in Fu--Fu~\cite[Section~16]{FuFu2026};
related degree-decreasing methods for mixed-modulus circuits include
Grolmusz~\cite{GrolmuszDegree2001} and
Grolmusz--Tardos~\cite{GrolmuszTardos2000}.

\subsection{Circuit conventions and the exact characteristic-three encoding}
\label{sec:circuit-encoding}
Fix an odd integer $q>1$ with $\gcd(3,q)=1$. We use the target
$F_{q,n}$ from~\eqref{eq:target}. Here $k$ denotes the fixed bottom fan-in bound, independently of
the retained-set size in the preceding proofs. A strictly layered
$\MOD_2\circ\MOD_3\circ\MOD_2[k]$ circuit has one top parity gate,
$M$ middle $\MOD_3$ gates, and $B$ bottom parity gates, each bottom
gate using at most $k$ original input bits. The symbol $M$ is
reserved here for the number of middle gates; $m$ in the earlier
product model remains the number of polynomial factors. We permit a fixed output
bit to be complemented, and permit any fixed residue convention at a
middle gate. Constant gates can be eliminated and their fixed effect
absorbed into a final sign. Repeated inputs to the top parity gate
cancel in pairs, so each middle gate may be assumed to feed the top
exactly once when it is relevant. Write $t_j\ge1$ for the number of
bottom-to-middle wires entering middle gate $j$ and set
\begin{equation}\label{eq:circuit-size}
 E(C)=\sum_{j=1}^M(t_j+1)^2,\qquad
 W(C)=\sum_{j=1}^M t_j,\qquad
 G(C)=B+M+1.
\end{equation}
Here $G(C)$ is the total number of gates; we reserve the plain
$S$ for polynomial occurrence cost throughout.
The \emph{simple circuit} convention means that between a given
bottom gate and a given middle gate there is at most one wire. It is
used only when converting occurrence cost to the number of gates;
then $t_j\le B$. The wire and weighted-fan-in bounds do not require
this simplicity assumption.

To apply occurrence lower bounds to circuits,
we first need an exact algebraic translation.  Each bottom parity gate
becomes a signed monomial; each middle modulo-three test becomes a
quadratic expression in its residue polynomial.  The following lemma
keeps track of the degree and the syntactic occurrence cost of this
translation.

\begin{lemma}[Exact product encoding for middle $\MOD_3$ gates]
\label{lem:circuit-encoding}
For every fixed positive integer $k$, any circuit $C$ as above
computing $F_{q,n}$ satisfies
\begin{equation}\label{eq:circuit-encoding}
 L_{2k}^{(3,q)}(n)\le 2k\sum_{j=1}^M(t_j+1)^2
 =2k E(C).
\end{equation}
In particular, $C$ induces an exact product representation over
$\F_3$ of functional degree at most $2k$, without assuming
that the original polynomial factors are symmetric or homogeneous.
\end{lemma}
\begin{proof}
Write original Boolean input bits as $b_i\in\{0,1\}$ and
set $x_i=(-1)^{b_i}\in\{\pm1\}$. A bottom parity gate on an input
set $A$ of size at most $k$ has signed output
$M_A(x)=\epsilon_A\prod_{i\in A}x_i$, where
$\epsilon_A\in\{\pm1\}$ accommodates the complemented convention.
Its output bit is
\begin{equation}\label{eq:circuit-bit}
 y_A=\frac{1-M_A(x)}2=2(1-M_A(x))\quad\text{in }\F_3.
\end{equation}
For the $j$th middle gate let $c_j\in\F_3$ be its fixed
residue offset and define its residue polynomial $\rho_j$
(distinct from the quartic support hypergraph $H_i$):
\begin{equation}\label{eq:circuit-residue}
 \rho_j(x)=c_j+\sum_{a=1}^{t_j}2(1-M_{j,a}(x))\in\F_3[x_1,\ldots,x_n].
\end{equation}
It has functional degree at most $k$ and at most $t_j+1$
monomial terms before like terms are combined. For any $u\in\F_3$,
$1+u^2$ equals $+1$ when $u=0$ and $-1$ when $u\ne0$.
Consequently the signed output of the middle gate, up to a constant
sign $\epsilon_j\in\{\pm1\}$, is represented exactly by
\begin{equation}\label{eq:circuit-Q}
 Q_j(x)=1+\rho_j(x)^2,\qquad \deg_{\rm fun}(Q_j)\le2k.
\end{equation}
Expanding $\rho_j^2$ produces at most $(t_j+1)^2$ ordered products
of monomials of degrees at most $k$; every nonconstant term has
degree at most $2k$. The additional term $1$ costs no variable
occurrences. Reducing $x_i^2$ to $1$ and collecting like terms
can only decrease occurrence cost, so
\begin{equation}\label{eq:circuit-Q-occ}
 \occ(Q_j)\le 2k(t_j+1)^2.
\end{equation}
The top parity gate multiplies the signed outputs of its middle
inputs. Hence, for some constant $\epsilon\in\{\pm1\}$,
$F_{q,n}(x)=\epsilon\prod_{j=1}^M Q_j(x)$ on the sign cube.
Multiplying one factor by $\epsilon$ preserves its degree and its
variable-occurrence count. Summing~\eqref{eq:circuit-Q-occ}
proves~\eqref{eq:circuit-encoding}.

\par\smallskip\noindent\emph{Checking the syntactic cost carefully.}
Expand $\rho_j$ as a sum of at most $t_j+1$ monomials,
counting the constant as one possible term.  The ordered
square expansion selects a pair of these terms, so there are at
most $(t_j+1)^2$ contributions before collecting duplicates.
Each selected term has at most $k$ original input variables,
even after the signed parity gate is complemented; hence its
product with a second term has at most $2k$ variable appearances.
The constant term $1$ added to form $Q_j$ has zero occurrence
cost.  Reducing powers using $x_i^2=1$ or canceling equal terms
cannot increase this charged count.  Finally, the top parity
operation corresponds to multiplying signed outputs, so the
only potential discrepancy is a global constant sign, absorbable
into any factor without changing occurrence cost.

\end{proof}

An occurrence lower bound initially
controls the weighted fan-in quantity $E(C)$, not directly the number
of gates or wires.  Cauchy-type moment inequalities give a square-root
wire conversion, and the additional simple-circuit assumption controls
the middle fan-in by the bottom gate count to yield a cube-root gate
conversion.

\begin{proposition}[From occurrence cost to wires and gates]
\label{prop:circuit-conversion}
Let $C$ be a circuit as in \cref{lem:circuit-encoding}. Then
\begin{align}
 E(C)&\ge\frac{L_{2k}^{(3,q)}(n)}{2k},
 \label{eq:circuit-energy}\\
 W(C)&\ge\left(\frac{L_{2k}^{(3,q)}(n)}{8k}\right)^{1/2}.
 \label{eq:circuit-wires}
\end{align}
If $C$ is simple, then also
\begin{equation}\label{eq:circuit-gates}
 G(C)\ge \left(\frac{L_{2k}^{(3,q)}(n)}{2k}\right)^{1/3}.
\end{equation}
If every middle gate has fan-in at most $T\ge1$, then
\begin{equation}\label{eq:circuit-T}
 M\ge\frac{L_{2k}^{(3,q)}(n)}{2k(T+1)^2},\qquad
 W(C)\ge\frac{L_{2k}^{(3,q)}(n)}{8kT}.
\end{equation}
\end{proposition}
\begin{proof}
The first inequality is a rearrangement of
\eqref{eq:circuit-encoding}. For $t_j\ge1$,
\[
 \sum_j(t_j+1)^2\le4\sum_j t_j^2
 \le4\left(\sum_jt_j\right)^2=4W(C)^2.
\]
If the circuit is simple, $t_j\le B$ and hence
$E(C)\le M(B+1)^2\le(B+M+1)^3=G(C)^3$.
These two inequalities prove the second and third claims.
When $t_j\le T$, use
$E(C)\le M(T+1)^2$ and
$E(C)\le4\sum_j Tt_j=4TW(C)$ to obtain the
remaining bounds.

\par\smallskip\noindent\emph{Where the simplicity hypothesis enters.}
The wire estimate uses only $t_j\ge1$ and
$\sum_jt_j^2\le(\sum_jt_j)^2$, which follows by expanding the
square on the right and observing that all cross terms are
nonnegative.  It makes no restriction on repeated connections.
For the gate estimate, however, we need $t_j\le B$; this is
true only when a bottom gate cannot supply multiple wires to the
same middle gate.  Then $B+1\le G(C)$ and $M\le G(C)$,
which gives $E(C)\le G(C)^3$.
Finally, if $t_j\le T$, then $(t_j+1)^2\le4Tt_j$
because $t_j\ge1$; summing gives the linear-in-$W$ bound in
\eqref{eq:circuit-T}.  These are separate conversions of the same
weighted energy quantity.

\end{proof}

\subsection{What follows from the established cubic paper}
\label{sec:circuit-baseline}
The Fu--Fu cubic exponential theorem and degree-lifting theorem,
used here as stated in~\cite[Sections~14--16]{FuFu2026}, imply for fixed $d\ge4$
\begin{equation}\label{eq:circuit-base-L}
 L_d^{(3,q)}(n)
 =\Omega_{q,d}\!\left(
 \frac{n^{d/(d-3)}}{(\log(2+n))^{3/(d-3)}}\right).
\end{equation}
This deduction does not depend on our candidate quartic fifth-power
proof. Substituting $d=2k$ in \cref{prop:circuit-conversion} yields
the following baseline consequences.

It is useful to separate the consequences already
available from Fu--Fu's cubic result from those relying on the new
quartic argument.  The following baseline makes this comparison
explicit: it imports the cubic theorem and uses only the exact
encoding and standard degree lifting.

\begin{corollary}[Cubic-paper circuit bounds]\label{cor:circuit-base}
Fix an odd $q>1$ coprime to $3$. For each fixed $k\ge2$,
any strictly layered $\MOD_2\circ\MOD_3\circ\MOD_2[k]$ circuit
computing $F_{q,n}$ has
\begin{align}
 E(C)&=\Omega_{q,k}\!\left(
 \frac{n^{2k/(2k-3)}}{(\log(2+n))^{3/(2k-3)}}\right),
 \label{eq:circuit-baseE}\\
 W(C)&=\Omega_{q,k}\!\left(
 \frac{n^{k/(2k-3)}}{(\log(2+n))^{3/[2(2k-3)]}}\right).
 \label{eq:circuit-baseW}
\end{align}
For simple circuits, the gate count also satisfies
\begin{equation}\label{eq:circuit-baseS}
 G(C)=\Omega_{q,k}\!\left(
 \frac{n^{2k/[3(2k-3)]}}{(\log(2+n))^{1/(2k-3)}}\right).
\end{equation}
For $k=2$, in particular,
\[
 W(C)=\Omega_q(n^2/(\log(2+n))^{3/2}),\qquad
 G(C)=\Omega_q(n^{4/3}/\log(2+n)).
\]
For $k=1$, the degree-two product is a special case of degree three,
so the imported exponential cubic lower bound instead implies
$E(C),W(C),G(C)=\exp(\Omega_q(n))$ for simple circuits.
\end{corollary}
\begin{proof}
Fu--Fu's degree-lifting corollary is stated in
\eqref{eq:circuit-base-L}.  For $k\ge2$ the exact encoding
\cref{lem:circuit-encoding} produces factors of functional degree
at most $d=2k\ge4$.  Therefore
\[
 E(C)\ge\frac{L_{2k}^{(3,q)}(n)}{2k}
 =\Omega_{q,k}\!\left(
 \frac{n^{2k/(2k-3)}}{(\log(2+n))^{3/(2k-3)}}
 \right).
\]
The fixed $2k$ in the denominator changes only the implicit
constant.  By \cref{prop:circuit-conversion},
$W(C)\ge\sqrt{E(C)/4}$ and, for a simple circuit,
$G(C)\ge E(C)^{1/3}$.  Taking these roots divides both the
power of $n$ and the logarithmic power by two and three,
respectively, giving the displayed bounds.

For $k=2$, the degree is four, so the general wire exponent is
$k/(2k-3)=2$ and the gate exponent is $2k/[3(2k-3)]=4/3$.
For $k=1$ we cannot substitute $d=2$ into the displayed
fixed-degree formula, which was stated for $d\ge4$.  Instead,
monotonicity in the allowed degree gives
$L_2^{(3,q)}(n)\ge L_3^{(3,q)}(n)$, and Fu--Fu's
cubic theorem supplies the exponential lower bound for the
right-hand side.  The same square-root and cube-root conversions
preserve an exponential lower bound when the circuit is simple.

\par\smallskip\noindent\emph{Monotonicity at degree two.}
Allowing factors of larger functional degree can only enlarge
the set of product representations.  Hence the minimum cost is
nonincreasing with the permitted degree: $L_2\ge L_3$.
This is the direction needed for the bottom-fan-in-one case.
For an exponential lower bound $L_3\ge\exp(cn)$ with fixed
$c>0$, replacing $L_3$ by a fixed positive fraction and then
taking a square or cube root still yields $\exp(\Omega(n))$.
The same monotonicity is not used for $k\ge2$; those bounds
follow directly by substituting $d=2k$.

\end{proof}

\subsection{The conditional fifth-power improvement}
\label{sec:circuit-fifth}
The characteristic-three fifth-power estimate in
\cref{thm:three} remains a new research-draft claim requiring
independent verification. In this subsection it is therefore an
\emph{explicit hypothesis}, not a proven input. Together with
Fu--Fu's lifting principle it yields the implication
\begin{equation}\label{eq:circuit-hypothesis-lift}
 \underbrace{L_4^{(3,q)}(n)
 =\Omega_q(n^5/(\log(2+n))^5)}_{\text{fifth-power hypothesis}}
 \ \Longrightarrow\quad
 L_{2k}^{(3,q)}(n)=\Omega_{q,k}\!\left(
 \frac{n^{5k/(5k-8)}}{(\log(2+n))^{10/(5k-8)}}\right),\qquad k\ge2.
\end{equation}

Assuming the characteristic-three fifth-power
claim, the same conversion yields better bounds, especially for bottom
fan-in two.  The theorem is stated conditionally so that the
unverified quartic step is not confused with the exact algebraic
circuit encoding.

\begin{theorem}[Conditional $\MOD_2\circ\MOD_3\circ\MOD_2\lbrack k\rbrack$
size and wire bounds]\label{thm:circuit-fifth}
Fix an odd integer $q>1$ coprime to $3$ and a fixed $k\ge2$.
Assume the characteristic-three quartic estimate
\eqref{eq:three} and Fu--Fu's degree-lifting theorem.
Every simple strictly layered
$\MOD_2\circ\MOD_3\circ\MOD_2[k]$ circuit computing
$F_{q,n}$ exactly then satisfies
\begin{align}
 E(C)&=\Omega_{q,k}\!\left(
 \frac{n^{5k/(5k-8)}}{(\log(2+n))^{10/(5k-8)}}\right),
 \label{eq:circuit-newE}\\
 W(C)&=\Omega_{q,k}\!\left(
 \frac{n^{5k/[2(5k-8)]}}{(\log(2+n))^{5/(5k-8)}}\right),
 \label{eq:circuit-newW}\\
 G(C)&=\Omega_{q,k}\!\left(
 \frac{n^{5k/[3(5k-8)]}}{(\log(2+n))^{10/[3(5k-8)]}}\right).
 \label{eq:circuit-newS}
\end{align}
At bottom fan-in $k=2$ the bounds become
\begin{equation}\label{eq:circuit-fanin2}
 \boxed{\begin{gathered}
 E(C)=\Omega_q\!\left(\frac{n^5}{(\log(2+n))^5}\right),\\
 W(C)=\Omega_q\!\left(\frac{n^{5/2}}{(\log(2+n))^{5/2}}\right),\qquad
 G(C)=\Omega_q\!\left(\frac{n^{5/3}}{(\log(2+n))^{5/3}}\right).
 \end{gathered}}
\end{equation}
For $k=3$, the wire bound is superlinear:
\begin{equation}\label{eq:circuit-fanin3}
 W(C)=\Omega_q\!\left(
 \frac{n^{15/14}}{(\log(2+n))^{5/7}}\right).
\end{equation}
\end{theorem}
\begin{proof}
Assume the quartic fifth-power hypothesis
\eqref{eq:three}.  The independent-set recurrence proved in
\cref{sec:lifting} with base $(a_4,b_4)=(5,5)$ gives
for $d=2k$ the exponents
\[
 a_d=\frac{5d}{5d-16}=\frac{5k}{5k-8},
 \qquad
 b_d=\frac{20}{5d-16}=\frac{10}{5k-8}.
\]
This is exactly the occurrence bound
\eqref{eq:circuit-hypothesis-lift}.
The circuit encoding yields
$E(C)\ge L_{2k}^{(3,q)}(n)/(2k)$.
The elementary inequalities of \cref{prop:circuit-conversion}
then give
\[
 W(C)\ge\tfrac12 E(C)^{1/2},
 \qquad G(C)\ge E(C)^{1/3},
\]
where the second inequality uses the simple-circuit convention.
Substitution proves \eqref{eq:circuit-newE}--\eqref{eq:circuit-newS}.
When $k=2$, the displayed energy exponent is five and its
logarithmic denominator has power five; the square and cube
roots yield \eqref{eq:circuit-fanin2}.  When $k=3$ the energy
exponent is $15/7$, so the wire exponent is $15/14$ and the
logarithmic exponent is $5/7$, as in
\eqref{eq:circuit-fanin3}.

\par\smallskip\noindent\emph{The exponents after taking roots.}
For $d=2k$ the characteristic-three lifted occurrence exponent is
$5d/(5d-16)=5k/(5k-8)$ and its logarithmic exponent is
$20/(5d-16)=10/(5k-8)$.  The energy transfer preserves both
exponents because $2k$ is fixed.  Square-root conversion gives
$n^{5k/[2(5k-8)]}/\ell^{5/(5k-8)}$, while the cube root gives
$n^{5k/[3(5k-8)]}/\ell^{10/[3(5k-8)]}$.
For $k=3$ the energy exponent is $15/7$, and the wire exponent
is $15/14$.  This arithmetic makes explicit that the theorem's
numerical strengthening is conditional only through its
fifth-power occurrence input, not through the elementary root
conversions.

\end{proof}

\begin{table}[tb]
\centering\small
\caption{Gate and wire bounds for computing $\MOD_q$ with bottom
fan-in $k$. The fifth-power column is conditional on
\eqref{eq:three}. Entries are understood up to fixed positive
constants, with $\ell=\log(2+n)$.}
\label{tab:circuit}
\setlength{\tabcolsep}{5pt}
\begin{tabular}{@{}c>{\raggedright\arraybackslash}p{0.27\linewidth}>{\raggedright\arraybackslash}p{0.30\linewidth}@{}}
\toprule
$k$ & Cubic-only bound for $G(C)$ & Fifth-power bounds (conditional)\\\midrule
$1$ & $\exp(\Omega(n))$ & Same exponential bound\\
$2$ & $\Omega(n^{4/3}/\ell)$ & $G(C)=\Omega(n^{5/3}/\ell^{5/3})$\\
$3$ & $\Omega(n^{2/3}/\ell^{1/3})$ & $W(C)=\Omega(n^{15/14}/\ell^{5/7})$\\
$4$ & $\Omega(n^{8/15}/\ell^{1/5})$ & $W(C)=\Omega(n^{5/6}/\ell^{5/12})$\\
\bottomrule
\end{tabular}
\end{table}

\begin{remark}[Gate-count versus wire-count improvements]
\label{rem:circuit-trivial}
The target $F_{q,n}$ depends on each input variable, so bottom
fan-in at most $k$ requires at least $n/k$ useful bottom gates,
regardless of the product lower bound. Therefore
$G(C)\ge n/k$ and $W(C)\ge n/k$. For $k=3$, the conditional
wire exponent $15/14$ is superlinear.  The fixed-$k$ square-root and cube-root estimates likewise
do not yield superlinear wires or gates for all $k$.
\end{remark}

\subsection{Direct bounds for every bottom fan-in}
\label{sec:circuit-direct}
The lifting route of \cref{thm:circuit-fifth} loses polynomial exponent as $k$
grows. \Cref{thm:direct} does not.

The direct fixed-degree estimate avoids the
progressive loss in the polynomial exponent from independent-set
lifting.  For every fixed bottom fan-in $k$, its degree-$2k$
substitution therefore retains exponent five in the weighted
energy, and exponent $5/2$ in the derived wire bound.

\begin{theorem}[Conditional bounds via the direct degree-$d$ estimate]\label{thm:circuit-direct}
Fix an odd $q>1$ coprime to $3$ and a fixed integer $k\ge2$
(here $k$ denotes bottom fan-in, not the retained-set size used in the proofs).
Assume the external inputs of
\cref{thm:quartic} for $p=3$ and the new proofs of \cref{thm:three,thm:direct}. Every
simple strictly layered $\MOD_2\circ\MOD_3\circ\MOD_2[k]$ circuit $C$ computing $F_{q,n}$ satisfies,
with $e_2=5$ and $e_k=2k+2$ for $k\ge3$,
\begin{align}\label{eq:circuit-direct}
 E(C)&=\Omega_{q,k}\!\left(\frac{n^5}{(\log(2+n))^{e_k}}\right),\nonumber\\
 W(C)&=\Omega_{q,k}\!\left(\frac{n^{5/2}}{(\log(2+n))^{e_k/2}}\right),\\
 G(C)&=\Omega_{q,k}\!\left(\frac{n^{5/3}}{(\log(2+n))^{e_k/3}}\right).\nonumber
\end{align}
\end{theorem}
\begin{proof}
Fix $k\ge2$.  Each middle modulo-three gate is encoded by a
factor of functional degree at most $2k$ by
\cref{lem:circuit-encoding}.  If $k=2$, use the
characteristic-three quartic estimate
\[
 L_4^{(3,q)}(n)=\Omega_q(n^5/\ell^5),
 \qquad \ell=\log(2+n),
\]
so the desired logarithmic exponent is $e_2=5$.
If $k\ge3$, apply \cref{thm:direct} with $d=2k$:
\[
 L_{2k}^{(3,q)}(n)=\Omega_{q,k}
       \left(n^5/\ell^{2k+2}\right).
\]
Both cases can thus be written as
$L_{2k}^{(3,q)}(n)=\Omega_{q,k}(n^5/\ell^{e_k})$.
By \cref{prop:circuit-conversion},
\[
 E(C)\ge\frac{L_{2k}^{(3,q)}(n)}{2k},\quad
 W(C)\ge\sqrt{\frac{L_{2k}^{(3,q)}(n)}{8k}},\quad
 G(C)\ge\left(\frac{L_{2k}^{(3,q)}(n)}{2k}\right)^{1/3}.
\]
Since $k$ is fixed, its appearance in the denominators changes
only the implicit constants.  Taking roots proves the three
asserted exponents for $n$ and for $\ell$.  The gate inequality
requires a simple circuit; the energy and wire inequalities do
not.

\par\smallskip\noindent\emph{Checking the endpoint $k=2$.}
The characteristic-three quartic proof is stronger in its
logarithmic denominator than the general fixed-degree theorem:
for $d=4$, it gives $\ell^{-5}$ rather than $\ell^{-6}$.
This is why the theorem splits off $k=2$, instead of applying
the direct bound with $d=2k$ uniformly.  For $k\ge3$, substituting
$d=2k$ into $d+2$ gives $2k+2$.  The square- and cube-root
conversions divide this exponent by two and three,
respectively.  All lower bounds hold for fixed $k$ as $n\to\infty$;
the implicit constants do not claim uniformity as $k$ grows.

\end{proof}

\begin{table}[tb]
\centering\small
\caption{Gate and wire bounds for $\MOD_q$ with bottom fan-in $k$ (with $\ell=\log(2+n)$).
The last column is conditional on the new proofs of this draft.}
\label{tab:circuit-direct}
\begin{tabular}{@{}c l l@{}}\toprule
$k$ & Cubic-only bound for $G(C)$ & Direct bounds (conditional)\\\midrule
$2$ & $\Omega(n^{4/3}/\ell)$ & $G(C)=\Omega(n^{5/3}/\ell^{5/3})$, $W(C)=\Omega(n^{5/2}/\ell^{5/2})$\\
$3$ & $\Omega(n^{2/3}/\ell^{1/3})$ & $G(C)=\Omega(n^{5/3}/\ell^{8/3})$, $W(C)=\Omega(n^{5/2}/\ell^{4})$\\
$4$ & $\Omega(n^{8/15}/\ell^{1/5})$ & $G(C)=\Omega(n^{5/3}/\ell^{10/3})$, $W(C)=\Omega(n^{5/2}/\ell^{5})$\\\bottomrule
\end{tabular}
\end{table}

\begin{remark}[Comparison with \cref{thm:circuit-fifth}]
For $k=2$ the bounds coincide. For $k\ge3$ the direct bounds are strictly stronger in the
polynomial exponent: for $k=3$ the wire exponent rises from $15/14$ to $5/2$, and the $n^{5/3}$ gate bound exceeds the trivial $n/k$,
whereas the lifted gate exponent $5/7$ did not
(\cref{rem:circuit-trivial}). Both rest on the same external inputs.
\end{remark}

\subsection{General odd prime fields and middle modulo-p gates}
\label{sec:circuit-anyprime}
The prime-field extension has a natural circuit interpretation,
provided one also changes the \emph{middle} modulus of the
circuit. Bounds for products over $\F_p$ do not automatically imply
new bounds for circuits whose middle layer still tests modulo three.
The general conversion uses Fermat's theorem instead of the square
identity special to $\F_3$.

The characteristic-three identity
$1+u^2\in\{\pm1\}$ has a standard prime-field analogue via
Fermat's theorem.  The next proposition redoes the circuit conversion
for middle modulo-$p$ gates; the degree and cost now grow by the
fixed factor $p-1$.

\begin{proposition}[Prime-field circuit-to-product transfer]
\label{prop:circuit-prime}
Let $p\ge3$ be a fixed odd prime, $q>1$ an odd integer with
$\gcd(p,q)=1$, and $k\ge1$. For a strictly layered
$\MOD_2\circ\MOD_p\circ\MOD_2[k]$ circuit $C$ computing
$F_{q,n}$, let $M$ be its number of middle gates and $B$ its
number of bottom gates. For $1\le j\le M$, let $t_j\ge1$
be the $j$th middle-gate fan-in, and define
$W(C)=\sum_{j=1}^{M}t_j$, $G(C)=B+M+1$, and
$E_p(C)=\sum_{j=1}^M(t_j+1)^{p-1}$. Then
\begin{equation}\label{eq:circuit-p-transfer}
 L_{(p-1)k}^{(p,q)}(n)
 \le (p-1)k E_p(C).
\end{equation}
Consequently,
\begin{equation}\label{eq:circuit-p-convert}
 W(C)\ge\tfrac12\left(
 \frac{L_{(p-1)k}^{(p,q)}(n)}{(p-1)k}\right)^{\!1/(p-1)}.
\end{equation}
For simple circuits, also
\begin{equation}\label{eq:circuit-p-gate}
 G(C)\ge\left(
 \frac{L_{(p-1)k}^{(p,q)}(n)}{(p-1)k}
 \right)^{\!1/p}.
\end{equation}
\end{proposition}
\begin{proof}
A bottom parity gate of fan-in at most $k$ produces the
signed monomial $M_A(x)=\epsilon_A x_A$ and Boolean bit
$y_A=(1-M_A(x))/2\in\F_p$. Let $c_j\in\F_p$ be the
fixed residue offset at middle gate $j$ and define
$\rho_j(x)=c_j+\sum_{a=1}^{t_j}y_{j,a}(x)$, of degree at most $k$ and
at most $t_j+1$ monomial terms. Since every $u\in\F_p$
satisfies $u^{p-1}=0$ for $u=0$ and $1$ otherwise,
\begin{equation}\label{eq:circuit-pQ}
 Q_j(x)=1-2\rho_j(x)^{p-1}\in\F_p[x_1,\ldots,x_n]
\end{equation}
is exactly $+1$ at residue zero and $-1$ at nonzero
residue. Thus $\deg_{\rm fun}Q_j\le(p-1)k$, and
expanding the $(p-1)$st power yields at most
$(t_j+1)^{p-1}$ ordered monomial products, each with at most
$(p-1)k$ variable occurrences. The top parity gate gives
$F_{q,n}=\epsilon\prod_jQ_j$; taking occurrence costs proves
\eqref{eq:circuit-p-transfer}. For $t_j\ge1$ we have
$E_p(C)\le2^{p-1}\sum_jt_j^{p-1}\le(2W(C))^{p-1}$.
For simple circuits $t_j\le B$, whence
$E_p(C)\le M(B+1)^{p-1}\le G(C)^p$.
These estimates prove both conversion bounds.

\par\smallskip\noindent\emph{Prime-field cost and gate conversion.}
The exponent $p-1$ in $\rho_j^{p-1}$ is fixed, so expanding it
into ordered products of monomial terms contributes at most
$(t_j+1)^{p-1}$ terms of degree at most $(p-1)k$.
The equality $u^{p-1}=\I[u\ne0]$ is valid in $\Fp$ by Fermat's
theorem, making $Q_j=1-2u^{p-1}$ exactly sign-valued.
For the wire bound, if $\alpha=p-1\ge2$ and $t_j\ge0$, then
$\sum_jt_j^\alpha\le(\sum_jt_j)^\alpha$ by expanding the
nonnegative integer power of the sum.  Therefore
$E_p(C)\le2^{\alpha}W(C)^\alpha$ and
$W(C)\ge\frac12(E_p(C))^{1/\alpha}$.
The gate conversion uses $t_j\le B$ for simple circuits,
whence $E_p(C)\le M(B+1)^\alpha\le G(C)^{\alpha+1}$.

\end{proof}

The field-general encoding is an exact
statement for every fixed odd prime.  Combining it with either the
iterative lifting bound or the candidate direct fifth-power estimate
gives quantitative circuit consequences.  Both families remain
conditional on their stated product lower-bound hypotheses.

\begin{corollary}[Conditional general-prime-field circuit bounds]
\label{cor:circuit-prime}
Assume the proposed odd-prime-field quartic bound
\eqref{eq:quartic-main} and the lifting theorem.
For every fixed odd prime $p\ge5$, odd integer $q>1$ with
$\gcd(p,q)=1$, and positive integer $k$, set $d=(p-1)k$.
Then $d\ge4$, and every simple strictly layered
$\MOD_2\circ\MOD_p\circ\MOD_2[k]$ circuit computing
$F_{q,n}$ exactly has
\begin{align}
 E_p(C)&=\Omega_{p,q,k}\!\left(
 \frac{n^{5d/(5d-16)}}{(\log(2+n))^{24/(5d-16)}}\right),
 \label{eq:circuit-primeE}\\
 W(C)&=\Omega_{p,q,k}\!\left(
 \frac{n^{5d/[(p-1)(5d-16)]}}{(\log(2+n))^{24/[(p-1)(5d-16)]}}\right),
 \label{eq:circuit-primeW}\\
 G(C)&=\Omega_{p,q,k}\!\left(
 \frac{n^{5d/[p(5d-16)]}}{(\log(2+n))^{24/[p(5d-16)]}}\right).
 \label{eq:circuit-primeS}
\end{align}
These statements are \emph{conditional} on the new quartic proof.
For $p=3$, use the sharper bounds of
\cref{thm:circuit-direct} instead. With \cref{thm:direct} in place of the lifting
theorem one obtains, for $d=(p-1)k$,
$E_p(C)=\Omega(n^5/\ell^{d+2})$, $W(C)=\Omega(n^{5/(p-1)}/\ell^{(d+2)/(p-1)})$ and
$G(C)=\Omega(n^{5/p}/\ell^{(d+2)/p})$ with $\ell=\log(2+n)$; the wire bound is
superlinear only for $p=5$, where it reads $n^{5/4}/\ell^{(4k+2)/4}$, and the gate
exponent $5/p$ is at most $1$ for every $p\ge5$.
\end{corollary}
\begin{proof}
Put $d=(p-1)k\ge4$, and write
$\ell=\log(2+n)$.  The lifted product lower bound
\cref{thm:all}, under its explicit fifth-power hypothesis,
gives
\[
 L_d^{(p,q)}(n)=\Omega_{p,q,k}
   \left(\frac{n^{a_d}}{\ell^{b_d}}\right),
 \qquad
 a_d=\frac{5d}{5d-16},\quad
 b_d=\frac{24}{5d-16}.
\]
The exact transfer \cref{prop:circuit-prime} first gives
$E_p(C)\ge L_d^{(p,q)}(n)/((p-1)k)$.
Its wire conversion gives
$W(C)\ge \frac12(E_p(C))^{1/(p-1)}$, and for simple
circuits its gate conversion gives $G(C)\ge (E_p(C))^{1/p}$.
Since $p,k$ are fixed, all factors depending only on them are
absorbed into the $\Omega_{p,q,k}$ constants.  Taking the indicated
roots divides both $a_d$ and $b_d$ by $p-1$ or by $p$, respectively.
This proves \eqref{eq:circuit-primeE}--\eqref{eq:circuit-primeS}.

For the additional direct alternative in the statement, use
\cref{thm:direct} instead of the lifted bound:
\[
 L_d^{(p,q)}(n)=\Omega_{p,q,k}
   \left(\frac{n^5}{\ell^{d+2}}\right).
\]
The same three conversions yield exponents
$5$, $5/(p-1)$, and $5/p$ for $E_p,W,G$, and logarithmic
powers $d+2$, $(d+2)/(p-1)$, and $(d+2)/p$.
For $p=5$, the wire exponent is $5/4$; for larger odd primes
it is at most $5/6$.  This calculation also explains why the
fixed prime field must be specified when comparing wire or
gate exponents.

\par\smallskip\noindent\emph{Separating the two fifth-power routes.}
The first group of exponents comes from the \emph{iterated}
recurrence with base $(5,6)$; its degree parameter is
$d=(p-1)k$.  The later displayed direct alternative uses the
four-shadow theorem and therefore retains exponent five for
$E_p(C)$ even when $d>4$.  Both routes feed into the same
exact inequality $E_p(C)\ge L_d/((p-1)k)$.
Taking an $(p-1)$st root yields wire exponent $5/(p-1)$
for the direct route, whereas taking a $p$th root yields gate
exponent $5/p$.  For any odd prime $p\ge5$ these are at most
$5/4$ and $1$, respectively.  Consequently the statement
should not be read as giving superlinear gate bounds for general
middle moduli $p\ge5$.

\end{proof}

\begin{remark}[Middle $\MOD_p$ gates with $p\ge5$]
For $p\ge5$ the conditional exponents of \cref{cor:circuit-prime} are
modest: the gate exponent $5/p$ is at most $1$, so it does not beat the
trivial bound $G(C)\ge n/k$ of \cref{rem:circuit-trivial}, and the wire
exponent $5/(p-1)$ is at most $5/4$.  We therefore make no claim of a
superlinear gate bound for middle $\MOD_p$ gates with $p\ge5$.
\end{remark}

\begin{remark}[Precise limitations of the circuit conclusions]
\label{rem:circuit-limits}
The bounds are for exact computation of one specified signed
$\MOD_q$ predicate. The improved numerical fifth-power consequences in this section
remain conditional. They do not establish lower bounds for every
Boolean function or for unrestricted
$\MOD_2\circ\MOD_3\circ\MOD_2$ circuits: without fixed bottom
fan-in, the degree $2k$ can grow with $n$ and the fixed-degree
lifting result does not apply. The gate-count conversions of the conditional fifth-power bounds
require a simple-circuit convention.
Most importantly,
although the circuit-to-product lemmas are exact, the new numerical
fifth-power improvements are conditional on the unrefereed quartic
argument. No superpolynomial unrestricted-circuit lower bound is
asserted.
\end{remark}

\section{Status of the claims and of the imported results}\label{sec:status}
For the reader's convenience we record, claim by claim, what is proved in
this paper, what is imported from the published literature, and what is
imported from unrefereed work.  ``Proved here'' means proved from the
imported inputs; it does not mean independently refereed.
\begin{description}[leftmargin=1.1cm,style=nextline]
\item[Proved here, given the inputs.] The coefficient-observation,
 fiber, and calibration lemmas (\cref{lem:coef,lem:fiber,prop:calibration});
 selector-aware clustering (\cref{lem:cluster}); the Lucas--Vandermonde
 parity extraction (\cref{lem:lucas}), which we also checked numerically
 for $p\in\{3,5,7,11,13,17,29,97,193\}$; the selector and term-count
 lemmas (\cref{lem:ratio-selector,lem:term-count,lem:ratio-selector-d});
 the full-parity obstruction (\cref{lem:targetparity}), checked
 numerically on $624$ triples $(p,q,M)$, where the exceptional residues
 were exactly those allowed by the proof; the forcing propositions
 (\cref{prop:force,prop:force-d}); the incidence and moment counts
 (\cref{lem:incidence,lem:moment}) and hence \cref{thm:quartic,thm:direct};
 the degree-lifting argument (\cref{lem:independent,prop:recurrence}, \cref{thm:all});
 the characteristic-three exchange and factorial multiplicity
 (\cref{lem:exchange,lem:factorial}) and hence \cref{thm:three}; and the
 exact circuit encodings and root conversions of
 \cref{lem:circuit-encoding,prop:circuit-conversion,prop:circuit-prime}.
 The numerical consequences in \cref{thm:circuit-fifth,thm:circuit-direct}
 and \cref{cor:circuit-prime} are conditional exactly on the quartic and
 direct fifth-power theorems.
\item[Published inputs.] \cref{thm:corr} is Theorem~1.1 of
 Green--Roy--Straubing~\cite{GRS2005}; \cref{thm:cubic} for $p>3$ follows
 from Corollary~1.10(iii) of Karam~\cite{Karam2026}, derived in
 \cref{sec:external}; \cref{prop:two} uses the immunity theorem of Beck and
 Li~\cite{BeckLi2013}, which we cite from its arXiv version.  Lucas's
 theorem, Vandermonde's identity, and Fermat's little theorem are
 classical.
\item[Unrefereed inputs.] The characteristic-three case of
 \cref{thm:cubic}, i.e.\ Lemma~12 of~\cite{FuFu2026}, is used in
 \cref{thm:three} and in \cref{thm:quartic,thm:direct} when $p=3$.  The
 cubic exponential bound and degree lifting of~\cite{FuFu2026} enter only
 the comparison in \cref{tab:intro-bounds} and the baseline corollary
 \cref{cor:circuit-base}, never the new proofs.  We note that the
 statements in~\cite{FuFu2026} are not uniform in their hypotheses on the
 target modulus: the abstract allows odd $q$ coprime to the field
 characteristic, whereas some theorems there are written for a prime
 target modulus.  Our baseline comparisons should therefore be read in the
 generality in which~\cite{FuFu2026} proves them.
\item[Not established.] Any unconditional statement for unrestricted
 circuits, for degree growing with $n$, or for $p=2$ in the signed model.
\end{description}

\section{Interpretation, mathematical dependencies, and open directions}
\label{sec:discussion}
The proposed $n^5$ results rely on two external ingredients: the
bounded-affine-observation description of nonvanishing cubics
(\cref{thm:cubic}) and the fixed-degree mixed-modulus correlation estimate
(\cref{thm:corr}). The latter is published \cite{GRS2005}; the former is
derived here from Karam's published restricted-range rank theorem
\cite{Karam2026} when $p\ge5$, and imported from Fu--Fu~\cite[Lemma~12]{FuFu2026}
when $p=3$.
Neither external theorem alone supplies the proposed fifth-power gain.
That gain rests on the new synchronization, selector clustering,
matching-incidence, and direct fixed-degree cover arguments.

The key remaining checks are the quantifier order in heavy-factor calibration,
the uniformity of the mixed-modulus correlation bound for all coefficient
observations, the common partition for every selector term, the unordered
matching moment, and the characteristic-three exchange multiplicity.
In addition, an independent audit should confirm (i) that the
cubic inputs (Lemma~12 and, for $p>3$, Lemma~36 of~\cite{FuFu2026}
together with Karam's corollary under the hypotheses $3<p$ and alphabet
$\{\pm1\}$) yield the uniform constant $R_p$ of \cref{thm:cubic};
(ii) that the Green--Roy--Straubing estimate is uniform over all
coefficient choices, including the linear combinations arising in the
character expansion of a heavy fiber, with coprime moduli; (iii) that
the budget $J\le(m+\Delta)^\Delta2^{4r\Delta}$ stays inside the
clustering family size after all ratio and selector expansions;
(iv) for the four-shadow argument, that the cover hits every set of
four unassigned retained coordinates inside any canonical support; and
(v) that the circuit encodings, which are exact algebraic identities,
are applied with the simple-circuit convention wherever gate counts are
converted.  The status is that of a checklist of verification tasks,
not a claim that independent verification has been carried out.
These arguments have not received independent verification, and all
fifth-power-dependent bounds should be treated as candidate results.

This paper's principal circuit contribution is its proposed improvement
in wires and weighted fan-in energy; the gate-count consequences are weaker
and are stated only under the simple-circuit convention.

Further possible improvements include reducing the $O(k^3)$ heavy-section
observation budget, proving exchange multiplicity for odd primes $p>3$,
and extending the fixed-field argument to growing prime fields.
\section{Conclusions}\label{sec:conclusion}
We formulated a fifth-power occurrence lower-bound program for exact products
of quartic and bounded-degree polynomials over fixed odd prime fields.
The candidate quartic bound is $\Omega(n^5/(\log n)^6)$, with a
characteristic-three refinement $\Omega(n^5/(\log n)^5)$; a direct
four-shadow cover gives a proposed $\Omega(n^5/(\log n)^{d+2})$
for each fixed degree $d\ge4$. The proof relies on imported cubic structure
and correlation estimates together with new heavy/light calibration,
selector clustering, and matching counting. Exact reductions give conditional
modular-circuit wire bounds, but the fifth-power proofs are not yet
independently certified.

\section*{Acknowledgment on AI assistance}
The authors used the AI assistant Claude (Anthropic) to help with
drafting, editing, and cross-checking parts of this manuscript.  The
mathematical claims, their proofs, and all responsibility for errors
remain with the authors.

\end{document}